\documentclass[AMA]{USG}
\usepackage{anyfontsize}
\usepackage[table]{xcolor}
\usepackage{colortbl}
\usepackage{booktabs}
\usepackage{multirow}
\usepackage{makecell}
\usepackage{pifont}
\usepackage{listings}
\usepackage{amsmath}
\usepackage{algorithm}
\usepackage{algpseudocode}
\usepackage{tikz}

\graphicspath{{./figures/}{./images/}}

\usetikzlibrary{svg.path}
\definecolor{orcidgreen}{HTML}{A6CE39}
\newsavebox{\orcidlogobox}
\AtBeginDocument{\sbox{\orcidlogobox}{\begin{tikzpicture}[x=1pt,y=1pt,yscale=-1]
  \fill[orcidgreen] svg {M256,128c0,70.7-57.3,128-128,128C57.3,256,0,198.7,0,128C0,57.3,57.3,0,128,0C198.7,0,256,57.3,256,128z};
  \fill[white] svg {M86.3,186.2H70.9V79.1h15.4v48.4V186.2z}
               svg {M108.9,79.1h41.6c39.6,0,57,28.3,57,53.6c0,27.5-21.5,53.6-56.8,53.6h-41.8V79.1z M124.3,172.4h24.5c34.9,0,42.9-26.5,42.9-39.7c0-21.5-13.7-39.7-43.7-39.7h-23.7V172.4z}
               svg {M88.7,56.8c0,5.5-4.5,10.1-10.1,10.1c-5.6,0-10.1-4.6-10.1-10.1c0-5.6,4.5-10.1,10.1-10.1C84.2,46.7,88.7,51.3,88.7,56.8z};
\end{tikzpicture}}}
\def\orchid#1{\,\href{#1}{\raisebox{-0.12em}{\resizebox{!}{0.95em}{\usebox{\orcidlogobox}}}}}

\definecolor{QPUTwinHeader}{HTML}{DCEAF5}
\definecolor{QPUTwinStripe}{HTML}{F3F7FA}
\definecolor{QPUTwinGroup}{HTML}{E8F0F7}
\definecolor{QPUTwinHighlight}{HTML}{DDF3EE}
\definecolor{QPUTwinNavy}{HTML}{17324D}
\definecolor{QPUTwinTeal}{HTML}{0B7285}
\definecolor{QPUTwinAlgorithm}{HTML}{F2F7FA}
\definecolor{QPUTwinMuted}{HTML}{607D8B}

\algrenewcommand{\alglinenumber}[1]{\textcolor{QPUTwinTeal}{\scriptsize #1}}
\algrenewcommand{\algorithmicrequire}{\textcolor{QPUTwinTeal}{\textbf{Require:}}}
\algrenewcommand{\algorithmicensure}{\textcolor{QPUTwinTeal}{\textbf{Ensure:}}}
\algrenewcommand{\algorithmicfor}{\textcolor{QPUTwinNavy}{\textbf{for}}}
\algrenewcommand{\algorithmicwhile}{\textcolor{QPUTwinNavy}{\textbf{while}}}
\algrenewcommand{\algorithmicloop}{\textcolor{QPUTwinNavy}{\textbf{loop}}}
\algrenewcommand{\algorithmicif}{\textcolor{QPUTwinNavy}{\textbf{if}}}
\algrenewcommand{\algorithmicthen}{\textcolor{QPUTwinNavy}{\textbf{then}}}
\algrenewcommand{\algorithmicelse}{\textcolor{QPUTwinNavy}{\textbf{else}}}
\algrenewcommand{\algorithmicdo}{\textcolor{QPUTwinNavy}{\textbf{do}}}
\algrenewcommand{\algorithmicend}{\textcolor{QPUTwinNavy}{\textbf{end}}}
\algrenewcommand{\algorithmicreturn}{\textcolor{QPUTwinTeal}{\textbf{return}}}
\algrenewcommand{\algorithmiccomment}[1]{\hfill\textcolor{QPUTwinMuted}{\(\triangleright\) #1}}
\newsavebox{\qputalgobox}
\newenvironment{qputalgorithmic}[1][0]{%
  \setlength{\fboxsep}{6pt}%
  \begin{lrbox}{\qputalgobox}%
  \begin{minipage}{\dimexpr\linewidth-2\fboxsep\relax}%
  \begin{algorithmic}[#1]%
}{%
  \end{algorithmic}%
  \end{minipage}%
  \end{lrbox}%
  \noindent\colorbox{QPUTwinAlgorithm}{\usebox{\qputalgobox}}\par%
}

\DeclareRobustCommand{\cmark}{\textcolor{green!45!black}{\ding{51}}}
\DeclareRobustCommand{\xmark}{\textcolor{red!70!black}{\ding{55}}}
\DeclareRobustCommand{\pmark}{\tikz[baseline=-0.55ex]{\fill[orange!85!black] (0,0) -- (90:0.85ex) arc (90:270:0.85ex) -- cycle; \draw[orange!85!black, line width=0.45pt] (0,0) circle (0.85ex);}}
\newcommand{\iq}{iQuantum2}

\lstdefinelanguage{yaml}{morekeywords={true,false},sensitive=false,morecomment=[l]{\#},morestring=[b]"}
\makeatletter
\def\@@articletype{\rule[-4\@p@t]{4\@p@t}{15\@p@t}{\arttypefont\bf\uppercase{\letterspace to 1.15\naturalwidth{\@articletype}}}}
\makeatother

\articletype{RESEARCH ARTICLE}

\received{Added at production}
\revised{Added at production}
\accepted{Added at production}
\journal{Software: Practice and Experience}
\volume{0}
\copyyear{2026}
\startpage{1}
\articledoi{10.1002/0000}

\begin{document}

\title{iQuantum2: An Integrated Toolkit with Multi-Architecture, Networking and Fault-Tolerance for Next-Generation Quantum Computing}

\author{Koustav Kumar Mondal}[https://orcid.org/0000-0003-1679-1030]

\author{Rajkumar Buyya}[https://orcid.org/0000-0001-9754-6496]

\titlemark{iQUANTUM2: MULTI-ARCHITECTURE, NETWORKING AND FAULT-TOLERANCE FOR QUANTUM COMPUTING}

\address{\let\authorsep\relax \orgdiv{Quantum Cloud Computing and Distributed Systems (qCLOUDS) Lab, School of Computing and Information Systems, }\orgname{The University of Melbourne, }\orgaddress{\state{Victoria, }\country{Australia}}}

\corres{Koustav Kumar Mondal (\email{kmondal@student.unimelb.edu.au})}


\abstract[ABSTRACT]{Quantum processing units (QPUs) of different architectures are offered as cloud services, quantum networks link them, error correction protects their workloads and quantum key distribution (QKD) secures links. Each existing simulator covers one part: iQuantum, a CloudSim-based toolkit for quantum clouds, describes every QPU by a few attributes and models neither networks nor failures, while network and error-correction simulators keep separate clocks. We have developed models for multi-architecture QPUs, quantum networking and fault tolerance and integrated them with iQuantum as iQuantum2, which now supports all of CloudSim~7 and its examples. Quantum tasks run on calibration-faithful digital twins of seven commercial QPUs, repeater networks, qubit-level communication and QKD links share the event clock with the cloud, and QPU failures, recovery and surface-code planning act on the same workloads. It also audits every accepted QKD key against what the eavesdropper learned. In three case studies and comparisons with seven tools and theory, iQuantum2 reproduces iQuantum, runs up to 95 times faster once two inherited quadratic list operations are made linear, and computes swapped fidelities exactly where SeQUeNCe errs by up to 0.245. The attribute model departs from the twins' hardware-time estimates by up to 6.7 times, a photon-number-splitting attack hides behind an accepted key, and checkpoints cut wasted QPU time from 2\,604 to 0.72\,s. Against GHZ states measured on four processors, the twins miss absolute fidelities by $-0.18$ to $+0.61$ and rank IQM Emerald below IBM Nighthawk, the reverse of the hardware, so their results are predictions of calibrated models.}

\maketitle

\section{Introduction}\label{sec:intro}

Quantum computers are becoming parts of distributed systems. Quantum processing units (QPUs) are costly to build and hard to operate, so most users reach them as shared cloud services~\cite{nguyen2024qfaas,beck2024integrating,gill2022taxonomy}. These services offer QPUs of different architectures. Trapped-ion devices connect every qubit to every other qubit but run gates slowly, while superconducting devices run gates in tens of nanoseconds on a sparse coupling map, so the same circuit takes a different time and reaches a different fidelity on each of them. Quantum networks have started to connect remote processors and memories~\cite{pompili2021multinode,hermans2022teleportation,knaut2024entanglement}, and distributed quantum computing is planned on top of them~\cite{caleffi2024distributed}. Error correction has crossed its threshold on hardware~\cite{google2023suppressing,google2025below}, so fault-tolerant workloads now need resource planning~\cite{gidney2021factor,bravyi2024high}. Quantum key distribution (QKD) already secures links over hundreds of kilometres~\cite{cao2022evolution,liu2023twinfield}, and hybrid workflows join all of these resources to classical high-performance and cloud systems~\cite{cranganore2024paving,shehata2026bridging}.

The behaviour that a user of such a system experiences emerges between these layers. A secure hybrid workflow waits for the key that its QKD link distils. A failed QPU delays every logical task that was planned for it. A distributed circuit is only as good as the entangled pairs that a repeater chain delivers. Resource management policies for these systems, such as QPU selection, entanglement routing and failure recovery, therefore have to be evaluated across layers before providers adopt them.

Real deployment is the most convincing way to evaluate a policy, but for quantum systems it is rarely possible. QPU time is billed per shot or per second, jobs wait in shared queues, and the devices are recalibrated so often that the same experiment cannot be repeated exactly. Quantum networks and fault-tolerant processors exist only as laboratory prototypes, so a policy for them cannot be tested on hardware at all. Simulation removes these constraints. It creates a virtual environment that reproduces the behaviour of the real system, lets a researcher change one parameter at a time, and repeats every run exactly. Modelling and simulation toolkits have long been a mainstay of distributed-systems research for these reasons~\cite{andreoli2025cloudsim7g,hewage2024express,wu2025cloudnativesim,riscomartin2023xdevs,mahmud2022ifogsim2}.

Simulators for quantum systems exist, but they share three limitations. First, each one simulates one layer in isolation. iQuantum~\cite{nguyen2024iquantum} models quantum clouds, NetSquid~\cite{coopmans2021netsquid}, SeQUeNCe~\cite{wu2021sequence} and QuNetSim~\cite{diadamo2021qunetsim} model quantum networks, and Stim~\cite{gidney2021stim} and PyMatching~2~\cite{higgott2025sparse} model error correction. None of them shares a clock with another, so a study that crosses layers must couple separate tools by hand, and the coupling itself becomes a source of error. Second, quantum cloud simulators describe a QPU by a single abstract architecture: a record of qubits, quantum volume and circuit layer operations per second (CLOPS)~\cite{proctor2022measuring}. Such a QPU never executes a circuit. Its timing comes from one formula for every architecture, and it produces neither measurement results nor a fidelity. Section~\ref{sec:cs1} shows that this formula departs by up to 6.7 times from the hardware time that calibrated digital twins of the same devices estimate. Third, a QKD simulator reports what the protocol analysis estimates about the eavesdropper, exactly as a physical experiment does. Security proofs bound this knowledge~\cite{portmann2022security,wiesemann2026decoy}, but an implementation error or a wrong assumption produces a key that looks secure and is not. A simulator knows what the eavesdropper really learned and could check every key, but none of the tools reviewed in Section~\ref{sec:related} does so.

To address these limitations, we have extended iQuantum, a CloudSim-based toolkit for quantum cloud computing, and redefined its core components around three new models: multi-architecture QPUs, quantum networking and fault tolerance. The extended toolkit, iQuantum2, now supports the full CloudSim~7~\cite{andreoli2025cloudsim7g}, with its container, network, power, geolocation and web-workload models and all 83 of its examples, next to all the functionality of iQuantum. Classical datacenters, QPUs, quantum networks, QKD links and fault-tolerant execution therefore share one event clock. QTasks run on QPUTwin digital twins~\cite{mondal2026qputwin} of seven commercial QPUs, which compute the time and fidelity that the attribute model can only assume. Repeater networks and a qubit-level communication engine deliver entanglement and keys on the same clock, and every QKD key is audited against the ground truth. QPU failures, recovery policies and surface-code planning act on the same QTasks. The new components are defined so that a researcher who knows iQuantum can use them without learning a new tool: every policy written for iQuantum runs unchanged, and declarative scenario files and a desktop application open the toolkit to users who do not write Java. The built-in policies for QPU selection, routing and recovery also serve as baselines for new policies. The main contributions of this paper are as follows.

\begin{itemize}
\item A multi-architecture QPU model in which QTasks execute on calibration-faithful digital twins of trapped-ion and superconducting QPUs next to the calibrated and generic QPUs of iQuantum. The simulation clock advances by each twin's hardware-time estimate, and every QTask carries measured counts and a fidelity. A corrected placement lottery assigns QTasks to QPUs of any architecture in linear time.
\item A quantum networking model that co-simulates repeater networks (heralded link generation, swapping, purification, memory decoherence, cutoffs and routing) with the cloud and the QPUs. A qubit-level engine emulates BB84 with decoy states, E91, teleportation and security primitives, QKD links supply key to encrypted workflows on the clock, and a ground-truth audit checks every accepted key against the eavesdropper's real knowledge.
\item A fault-tolerance model that injects QPU failures on the clock, recovers QTasks by retries and shot-level checkpoints, plans logical workloads for the rotated surface code and places them only on QPUs that can hold their plan, with a code-level engine that samples and decodes stabiliser codes.
\item A faithful successor of iQuantum that now supports the full CloudSim~7 engine: all 83 CloudSim~7 examples and all 14 iQuantum examples run in one toolkit, together with declarative scenarios, provenance-stamped vector reports and a desktop application.
\item A demonstration of these capabilities in three case studies, and a comparison with iQuantum, NetSquid, SeQUeNCe, QuNetSim, Stim, PyMatching~2, Qiskit Aer and analytic theory in accuracy, run time and memory.
\end{itemize}

The rest of the paper is organised as follows. Section~\ref{sec:related} reviews related work. Section~\ref{sec:components} describes how the new components of \iq{} extend CloudSim~7 and iQuantum. Section~\ref{sec:evaluation} evaluates \iq{} with three case studies and compares it with existing tools. Section~\ref{sec:conclusion} concludes the paper and outlines future work.


\begin{table*}[ht]
\caption{A summary of related tools and their comparison with \iq{} (\cmark{} built in, \pmark{} partly built in, \xmark{} not built in). A capability that a user can program on top of a tool counts as not built in.}
\label{tab:features}
\centering
\footnotesize
\setlength{\tabcolsep}{2.5pt}
\rowcolors{3}{QPUTwinStripe}{white}
\begin{tabular}{@{}l l c c c c c c c c c c@{}}
\toprule
\rowcolor{QPUTwinHeader}
\textbf{Tool} & \textbf{Venue} & \makecell{Classical\\cloud} & \makecell{QPU\\scheduling} & \makecell{Device-\\level\\QPUs} & \makecell{Repeater\\networks} & \makecell{Qubit-\\level\\protocols} & \makecell{QKD with\\decoys} & \makecell{Ground-\\truth\\audit} & \makecell{QEC\\decoding} & \makecell{QPU\\faults} & \makecell{Declarative\\scenarios} \\
\midrule
\rowcolor{QPUTwinGroup}
\multicolumn{12}{@{}l}{\textit{Quantum cloud and systems simulation}} \\
iQuantum~\cite{nguyen2024iquantum} & SPE'24 & \cmark & \cmark & \xmark & \xmark & \xmark & \xmark & \xmark & \xmark & \xmark & \xmark \\
QFaaS~\cite{nguyen2024qfaas} & FGCS'24 & \pmark & \cmark & \pmark & \xmark & \xmark & \xmark & \xmark & \xmark & \xmark & \pmark \\
Serverless model~\cite{cicconetti2025serverless} & TQE'25 & \pmark & \pmark & \xmark & \xmark & \xmark & \xmark & \xmark & \xmark & \xmark & \xmark \\
\rowcolor{QPUTwinGroup}
\multicolumn{12}{@{}l}{\textit{Quantum network and error-correction simulation}} \\
NetSquid~\cite{coopmans2021netsquid} & CommPhys'21 & \xmark & \xmark & \xmark & \cmark & \cmark & \xmark & \xmark & \xmark & \xmark & \xmark \\
SeQUeNCe~\cite{wu2021sequence} & QST'21 & \xmark & \xmark & \xmark & \cmark & \cmark & \pmark & \xmark & \xmark & \xmark & \pmark \\
QuNetSim~\cite{diadamo2021qunetsim} & TQE'21 & \xmark & \xmark & \xmark & \pmark & \cmark & \pmark & \xmark & \xmark & \xmark & \xmark \\
Stim + PyMatching~2~\cite{gidney2021stim,higgott2025sparse} & Quantum & \xmark & \xmark & \xmark & \xmark & \xmark & \xmark & \xmark & \cmark & \xmark & \xmark \\
\midrule
\rowcolor{QPUTwinHighlight}
\textbf{\iq{} (this work)} & -- & \cmark & \cmark & \cmark & \cmark & \cmark & \cmark & \cmark & \cmark & \cmark & \cmark \\
\bottomrule
\end{tabular}
\end{table*}

\section{Related Work}\label{sec:related}

Among simulators for quantum computing environments, iQuantum~\cite{nguyen2024iquantum} models a quantum cloud on CloudSim. It extends CloudSim with QPUs (QNodes) and quantum tasks (QTasks) to evaluate scheduling and offloading across the quantum cloud-edge continuum. However, it describes every QPU by the same few attributes and computes the duration of a QTask from its layers, shots and the CLOPS of the QPU, so the differences between architectures disappear. It also models neither quantum networks nor failures. QFaaS~\cite{nguyen2024qfaas} runs hybrid code as serverless functions on real providers and simulators, which makes it a framework for deployment rather than for repeatable experiments. Cicconetti~\cite{cicconetti2025serverless} evaluates hybrid serverless platforms with a trace-driven model, and Ghosh and Kuila~\cite{ghosh2026offloading} optimise the cost of offloading quantum tasks. Integration with high-performance computing has its own studies~\cite{beck2024integrating,shehata2026bridging,cranganore2024paving}, and Gill et al.\ survey the open systems problems of the quantum computing stack~\cite{gill2022taxonomy}. Circuit simulators such as PAS~\cite{bian2023pas} compute quantum states, but they do not model a device, a queue or a cloud. On the classical side, CloudSim~7G~\cite{andreoli2025cloudsim7g}, CloudSim Express~\cite{hewage2024express}, CloudNativeSim~\cite{wu2025cloudnativesim}, iFogSim2~\cite{mahmud2022ifogsim2} and the DEVS toolkit xDEVS~\cite{riscomartin2023xdevs} show how mature discrete-event simulation of distributed systems has become. None of these works executes quantum tasks under a device model, and none simulates networks or faults of QPUs.

Quantum network simulators form the second line of work. NetSquid~\cite{coopmans2021netsquid} models network components at the physical layer, with quantum states, noise and timing, and it scales to repeater chains of 1\,000 nodes. It requires a registered licence, and it leaves the QPUs that consume the pairs to the user. SeQUeNCe~\cite{wu2021sequence} is an open, customisable discrete-event stack that ranges from photon generation to network applications. Its entanglement management combines the fidelities of swapped pairs by multiplication, which Section~\ref{sec:sota} shows to underestimate long chains, and it has no model of a cloud or a QPU. QuNetSim~\cite{diadamo2021qunetsim} targets the development of network-layer protocols such as teleportation, superdense coding and QKD. Its hosts run as threads in real time, which keeps protocol code close to an implementation but makes statistical studies slow. Surveys describe repeater architectures~\cite{azuma2023repeaters}, quantum Internet services~\cite{singh2021internet}, the protocol stack~\cite{illiano2022stack} and distributed quantum computing~\cite{caleffi2024distributed}. All of these simulators stop at the network edge: a QPU that consumes the pairs, or a cloud that schedules the work, must be written by the user.

The third line studies error correction and fault tolerance. Stim~\cite{gidney2021stim} samples stabiliser circuits at very high rates. PyMatching~2 decodes them by minimum-weight perfect matching (MWPM) with sparse blossom~\cite{higgott2025sparse}, and union-find decoding runs in almost-linear time~\cite{delfosse2021almost}. Experiments show logical errors that fall with code distance~\cite{google2023suppressing,google2025below}, new codes reduce the overhead~\cite{bravyi2024high}, and resource estimates turn scaling laws into budgets of qubits and time~\cite{gidney2021factor}. These tools study a code or a workload in isolation. They cannot ask how QPU failures, recovery policies and queueing change the outcome of logical tasks, because none of them has a QPU that fails or a queue that waits.

The fourth line concerns quantum communication and security. QKD networks are deployed and standardised~\cite{cao2022evolution}. Their security rests on proofs that bound the eavesdropper's knowledge~\cite{portmann2022security}, including finite-size proofs for decoy-state BB84~\cite{wiesemann2026decoy,mizutani2026decoy}. Device-independent protocols certify keys by Bell tests~\cite{nadlinger2022experimental,zhang2022device}, and twin-field QKD reaches 1\,000\,km~\cite{liu2023twinfield}. Other primitives include quantum physical unclonable functions (PUFs)~\cite{arapinis2021qpuf} and quantum money~\cite{schiansky2023payments}. An experiment can only estimate the eavesdropper's knowledge, so a flawed analysis can accept an insecure key without anyone noticing. Testing quantum software meets the same problem: without a reference environment, results are hard to interpret~\cite{muqeet2024mitigating,ramalho2025testing,destefano2022software}. As Table~\ref{tab:features} shows, prior tools cover the capabilities in blocks. Cloud tools cover the first columns, network tools the middle ones and decoders a single column, so a study that needs a QPU, a network and a failure model at once has to join three tools by hand. None of the quantum cloud simulators executes circuits under a device model, so their timing comes from a formula and they report no fidelity, and none of them lets QPUs fail. The audit column is empty for every prior tool: a physical experiment has no ground truth to audit against, and the simulators that have one do not use it. Finally, studies are written as code that no tool validates, which makes them hard to check and to repeat. Aiming to close these gaps, we have extended and redefined the core components of iQuantum in the form of \iq{}. It provides one CloudSim~7 clock for all layers, digital twins in the loop for device-level QPUs, a ground-truth audit for QKD, failure injection and recovery for QPUs, and validated scenarios with provenance-stamped reports for repeatable studies. Its components are modular, so a researcher can use one of them alone or combine them in one environment.

\section{iQuantum2 Components}\label{sec:components}

\begin{figure}[t]
\centering
\includegraphics[width=\textwidth]{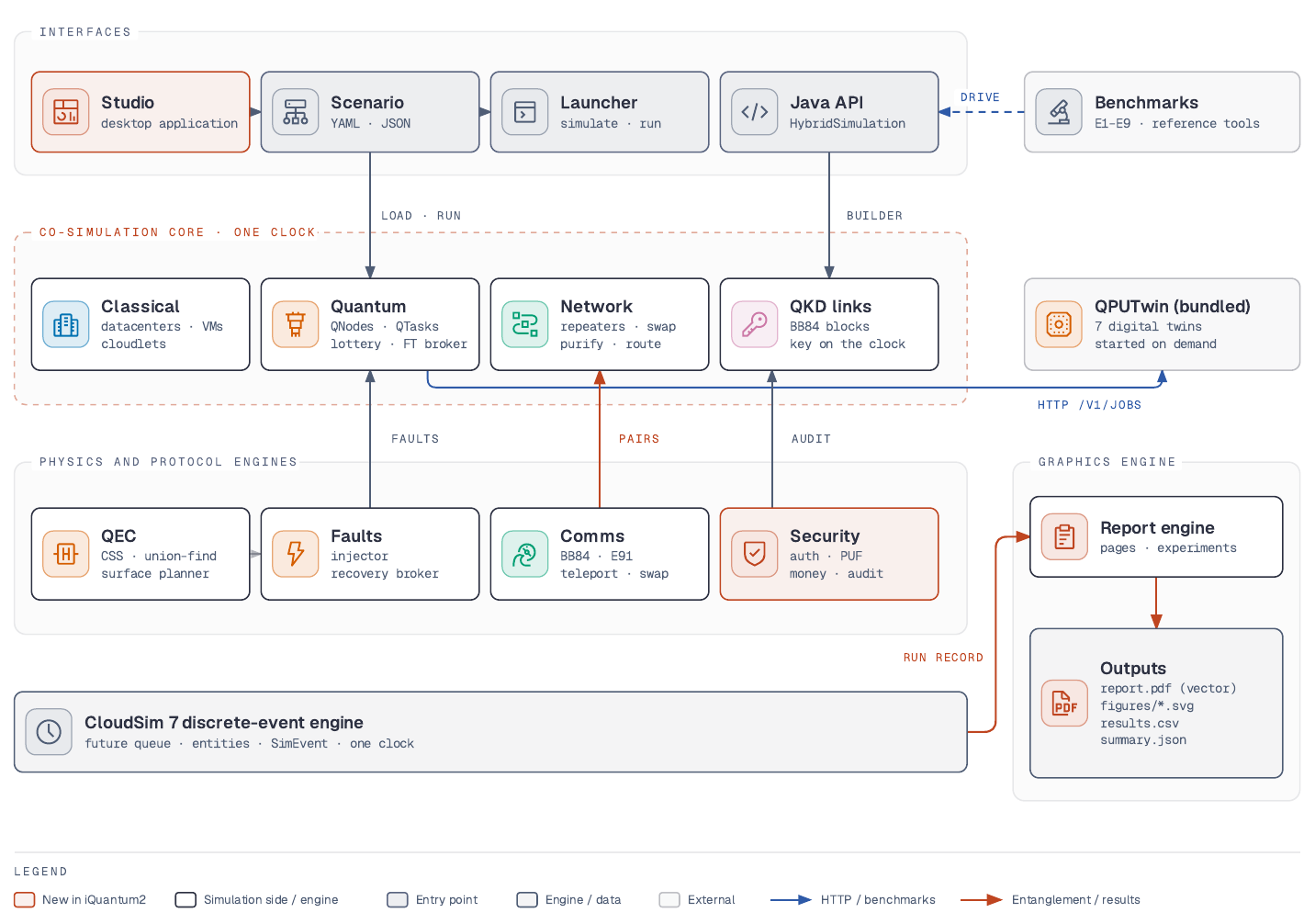}
\caption{Overview of \iq{} as an extension of CloudSim~7 and iQuantum. Four interfaces drive one co-simulation core on the CloudSim~7 clock. Engines for error correction, faults, communication and security plug into its sides. QTasks can run on the bundled QPUTwin twins, and every run becomes a vector report.}
\label{fig:architecture}
\end{figure}

To address the limitations of iQuantum in modelling different QPU architectures, quantum networks and failures, three new components, namely Multi-Architecture, Networking and Fault-Tolerance, have been implemented and included in \iq{}. Figure~\ref{fig:architecture} shows how these components extend CloudSim~7 and iQuantum. This section first describes the two foundations, then the shared clock that joins the components, and then each component in turn. It closes with the scenario language, the reports and the implementation.

\subsection{Foundations: CloudSim~7 and iQuantum}\label{sec:foundations}

CloudSim is an extensible framework for modelling and simulating cloud computing environments and their provisioning policies~\cite{andreoli2025cloudsim7g}. It derives every entity of a cloud, such as a datacenter, a host, a virtual machine (VM) or a broker, from the class \texttt{SimEntity}. Entities interact only by sending \texttt{SimEvent} objects to one another. The engine keeps one queue of future events sorted by simulation time, removes the earliest event and passes it to the \texttt{processEvent} method of its destination entity, which may in turn schedule new events. Simulated time therefore jumps from one event to the next, and a run of many hours of simulated time takes seconds of wall time. CloudSim~7 is the latest release of this engine. It adds containers, network-aware datacenters, power-aware hosts and VM consolidation, geolocation and web workload models, and it models nested virtualisation in one class hierarchy.

iQuantum~\cite{nguyen2024iquantum} built a quantum cloud on CloudSim. A \texttt{QDatacenter} hosts QPUs, called \texttt{QNode}s, and each QNode has a number of qubits, a qubit topology, a gate set, a quantum volume and a CLOPS value. Calibrated QNodes take these values from the published calibration data of IBM devices. A quantum task, \texttt{QTask}, is described by its qubits, circuit layers, shots and gate set. A \texttt{QBroker} submits QTasks to the datacenters, a \texttt{QTaskScheduler} queues them on a QNode, and a backtracking search maps the qubits of a QTask onto the topology of the QNode. Gateways and dedicated cloud and edge brokers move QTasks across the quantum cloud-edge continuum. A QTask runs for
\begin{equation}
\tau_{\mathrm{iQ}} = \frac{\ell \cdot s}{\mathrm{CLOPS}},
\label{eq:clops}
\end{equation}
where $\ell$ is the number of layers and $s$ the number of shots. iQuantum chooses among capable QNodes with a weighted lottery over their quantum volume and CLOPS. Equation~\eqref{eq:clops} is the same for every QPU, so iQuantum has one abstract architecture: a trapped-ion device with all-to-all connectivity and a superconducting device with a sparse coupling map differ only in their two attributes.

\iq{} keeps every class of iQuantum and now supports the full CloudSim~7.0.1 engine, so containers, network-aware datacenters, power-aware hosts, geolocation and web workloads can be simulated beside QPUs. All 83 CloudSim~7 examples and all 14 iQuantum examples run through one launcher. While porting the engine we fixed three defects that stopped some of its examples: a network datacenter cast every cloudlet to a network cloudlet, a disk-aware VM failed while it was being placed, and events addressed to an entity that had shut down crashed the engine.

\subsection{One clock for all components}\label{sec:clock}

Every new component of \iq{} is a set of CloudSim entities that schedule their work as events on the same future-event queue: a cloudlet finishes, a QTask returns, an entangled pair is heralded, a QKD block is distilled, a QPU fails. Because all components share the queue, their events interleave in time order and no component runs ahead of another. Separate simulators cannot interleave their events in this way, so effects that cross layers, such as a workflow that waits for key, appear only when the components share one queue.

\begin{figure}[t]
\centering
\includegraphics[width=0.9\textwidth]{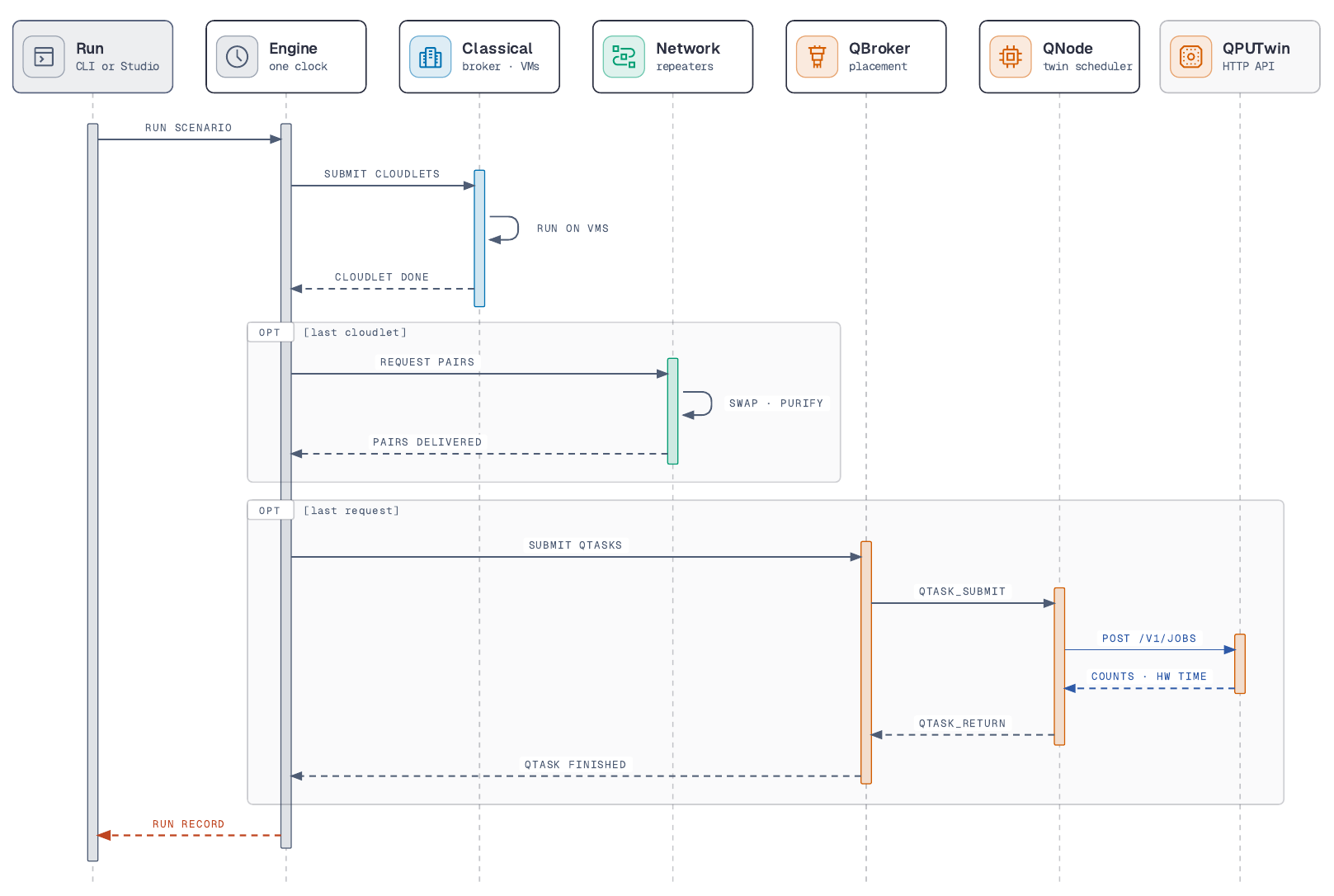}
\caption{One pipeline run on the event clock. The last cloudlet starts the entanglement requests, and the last delivered pair starts the QTasks. A QTask on a twin runs through the QPUTwin API, and the clock advances by the twin's hardware-time estimate before the QTask returns.}
\label{fig:sequence}
\end{figure}

Callbacks connect the components. The end of the last cloudlet can request entangled pairs, for example, and the arrival of the last pair can submit QTasks. Figure~\ref{fig:sequence} shows such a pipeline, and Listing~\ref{lst:java} builds one with the Java application programming interface (API) of the \texttt{HybridSimulation} builder. In this listing, the cloudlet ends at 10.01\,s of simulated time, the ten pairs arrive by 10.05\,s and the QTask runs until 110.05\,s. The run takes 91\,ms of wall time. Scenario files (Section~\ref{sec:scenario}) offer the same coupling without code, in an \texttt{independent} mode where every component starts at time zero and a \texttt{pipeline} mode where each stage starts when the previous one ends.

\begin{lstlisting}[language=Java,caption={A hybrid pipeline with the Java API: a cloudlet, then ten entangled pairs over 40\,km, then a QTask.},label={lst:java}]
HybridSimulation.Result r = HybridSimulation.builder("pipeline").quiet(true)
    .classical(c -> { c.addDatacenter("Cloud", 1, 4, 2000, 16_384);
                      c.addVm(2000, 1, 4096); c.addCloudlet(20_000, 1); })
    .quantum(q -> q.addDatacenter("QDC", q.newNode(27, 64, 2000)))
    .network(n -> n.addNode("LabA", 1.0).addNode("LabB", 1.0).connect("LabA", "LabB", 40))
    .onCloudletFinished((cl, s) -> s.network().request("LabA", "LabB", 10))     // then entanglement
    .onEntanglementFinished((req, s) -> s.quantum().addQTask(5, 100, 2000))     // then the QPU
    .run();
\end{lstlisting}

\subsection{Multi-Architecture}\label{sec:multiarch}

Commercial QPUs differ in ways that a scheduler must see. Trapped-ion devices such as Quantinuum Helios and IonQ Forte connect all qubits and reach low two-qubit errors, but their gates take tens to hundreds of microseconds. Superconducting devices such as IBM Heron and Google Willow run gates in tens of nanoseconds, but a circuit must be routed onto their sparse coupling maps, which adds swap gates and errors. The time of a job also includes fixed costs per job and per shot that depend on the control system of each vendor. Equation~\eqref{eq:clops} captures none of these effects. The Multi-Architecture component therefore lets a datacenter mix QNodes of several kinds: the calibrated IBM QNodes and generic QPUs of iQuantum, and digital twins of seven commercial devices of both architectures (Table~\ref{tab:twins}).

\textbf{Digital-twin QNodes.} QPUTwin~\cite{mondal2026qputwin} provides calibration-faithful twins of Quantinuum Helios, IonQ Forte, Rigetti Ankaa-3, IQM Emerald, IBM Heron~r3, IBM Nighthawk and Google Willow. Each twin compiles OpenQASM to the native gates of its vendor, routes the circuit on the device topology, applies a noise model built from the device calibration and estimates the hardware time of the job. \iq{} turns a twin into a QNode with the twin's qubits, coupling map and gate set. QPUTwin publishes no quantum volume or CLOPS, so \iq{} estimates both from the calibration, which lets the placement policies of iQuantum work for twins too. For a mean two-qubit error $\varepsilon$, the quantum volume is $2^m$ for the widest square circuit, of about $1.5\,m^2$ two-qubit gates, that keeps a two-in-three chance of no two-qubit error: $m = \lfloor\sqrt{\ln 1.5/(1.5\,\varepsilon)}\rfloor$, capped at the width of the device and at 30. CLOPS counts the $m$ layers of that circuit per second, $m/\bigl(m\,(t_2 + t_1) + t_r + t_s\bigr)$, for two- and one-qubit gate durations $t_2$ and $t_1$, readout time $t_r$ and per-shot overhead $t_s$. Both are proxies computed from the calibration, not results of the benchmark protocols.

On a twin QNode, the twin executes each QTask (Algorithm~\ref{alg:twin}). A QTask that carries an OpenQASM program runs that program. An abstract QTask, described by qubits, layers and shots as in the datasets of iQuantum, runs a reproducible brickwork circuit of the same width, seeded by the QTask so that a rerun gives the same circuit. Circuits wider than a synthesis limit (12 qubits by default) fall back to Equation~\eqref{eq:clops}, and the QTask records why. Deep circuits are truncated to a layer limit, and the returned time is scaled back to the full depth. The clock advances by the twin's hardware-time estimate, and the QTask carries the measured counts and, if requested, the Hellinger fidelity of the counts to the ideal distribution.

\begin{algorithm}[t]
\caption{Execution of a QTask on a twin QNode}\label{alg:twin}
\scriptsize
\begin{qputalgorithmic}[1]
\Require QTask $q$ arriving at time $t$; twin $D$; synthesis limits $n_{\max}$ (qubits) and $\ell_{\max}$ (layers)
\If{$q$ carries an OpenQASM program} \State $C \gets$ that program
\ElsIf{$q.\mathit{qubits} \le n_{\max}$} \State $C \gets$ brickwork circuit with $q.\mathit{qubits}$ qubits and $\min(q.\mathit{layers}, \ell_{\max})$ layers, seeded by $q$
\Else \State record the reason on $q$; $\tau \gets q.\mathit{layers}\cdot q.\mathit{shots}/\mathrm{CLOPS}$; \textbf{go to} line~\ref{alg:twin:done}
\EndIf
\State POST $C$ and $q.\mathit{shots}$ to $D$; receive counts $c$ and hardware time $h$ \Comment{QPUTwin \texttt{/v1/jobs}}
\If{the circuit was truncated} \State $h \gets h \cdot q.\mathit{layers} / \ell_{\max}$ \Comment{scale to the full depth} \EndIf
\State attach $c$, $h$ and, if requested, the Hellinger fidelity of $c$ to $q$; $\tau \gets h$
\State schedule the completion event of $q$ at time $t + \tau$ \label{alg:twin:done}
\end{qputalgorithmic}
\end{algorithm}

\textbf{Placement across architectures.} iQuantum places a QTask by lottery~\cite{nguyen2024iquantum}. Each candidate QNode $i$ holds tickets that grow with its quantum volume $Q_i$ and its CLOPS $C_i$, and a uniformly drawn ticket picks the winner. \iq{} computes the tickets as
\begin{equation}
t_i = \operatorname{round}\!\left(1 + 99\,\bigl(w_Q\,\hat Q_i + w_C\,\hat C_i\bigr)\right), \qquad
\hat x_i = \begin{cases} \dfrac{x_i - \min_j x_j}{\max_j x_j - \min_j x_j} & \text{if } \max_j x_j > \min_j x_j,\\[4pt] 1 & \text{otherwise,}\end{cases}
\label{eq:tickets}
\end{equation}
where $w_Q$ and $w_C$ weight the two attributes. A heterogeneous fleet makes ties in these attributes common, and the reports of \iq{}, which draw every placement, exposed two defects of the original rules in exactly these cases. First, when all candidates share one value of an attribute, iQuantum divided by zero: every candidate held zero tickets and the first QNode won every draw. Equation~\eqref{eq:tickets} gives every candidate full weight in that case. Second, iQuantum gave a QNode with identical copies as many tickets as there are copies, that is 2 or 3, while other QNodes held up to 100, so identical QNodes were almost never chosen. In \iq{} every QNode holds the tickets that its attributes earn. A legacy mode keeps the original rules for exact reproduction.

\textbf{Algorithm analysis.} iQuantum rescanned the candidate list for every candidate to count its identical copies, so assigning tickets to $|N|$ QNodes took $O(|N|^2)$ time. \iq{} counts identical candidates in one pass with a hash map keyed by quantum volume and CLOPS, and assigns all tickets in a second pass, which takes $O(|N|)$ time and $O(|N|)$ space per placement. Algorithm~\ref{alg:twin} adds one completion event per QTask, so the event count of a run does not grow with the circuit. Its cost on the simulation side is the construction of the brickwork circuit, $O(n\,\ell)$ for $n$ qubits and $\ell$ layers; the transpilation and noisy execution run inside the twin service and dominate the wall time of twin-backed runs. The duration of a QTask is a functional interface, \texttt{QTaskDurationModel}, so a user can replace Equation~\eqref{eq:clops} or Algorithm~\ref{alg:twin} with a model of their own and compare it with these two as baselines.

\subsection{Networking}\label{sec:networking}

The Networking component models how quantum information moves between QNodes. It has three parts: entanglement distribution over repeater networks, a qubit-level engine for quantum communication protocols, and QKD links whose keys are audited and consumed on the clock.

\subsubsection{Entanglement distribution}\label{sec:network}

A network is a graph of nodes with quantum memories and fibre links. An elementary link of length $L$ is generated by heralded attempts. Each attempt succeeds with probability $p = 10^{-\alpha L/10}\,\eta_d^2$, where $\alpha$ is the fibre attenuation and $\eta_d$ the detector efficiency, and it lasts $\max(1/r, L/c)$ for a source rate $r$ and the speed of light $c$ in fibre. Instead of simulating each failed attempt, \iq{} samples the number of attempts until success from the geometric distribution and schedules one heralding event, which keeps the event count independent of the loss. Every pair is tracked as a Werner state with parameter $w = (4F-1)/3$, where $F$ is its fidelity. This representation makes the main operations exact. A swap of two pairs gives
\begin{equation}
w = \eta_s\, w_1 w_2, \qquad F = \frac{1+3w}{4},
\label{eq:swap}
\end{equation}
where $\eta_s$ models an imperfect swap. A qubit stored for time $t$ in a memory with coherence time $T$ multiplies $w$ by $e^{-t/T}$. Pairs older than a cutoff are discarded, and end-to-end pairs can be purified with the BBPSSW protocol over several rounds. Equation~\eqref{eq:swap} composes exactly along a chain, whereas multiplying fidelities, as SeQUeNCe does~\cite{wu2021sequence}, underestimates the end-to-end fidelity of long chains (Section~\ref{sec:sota}).

Algorithm~\ref{alg:ent} shows how the network entity serves a request. The request names two end nodes, a number of pairs, a routing metric (hops, distance, expected generation time or fidelity), a cutoff, a minimum fidelity, a number of purification rounds and an optional deadline. Dijkstra's algorithm routes it under the chosen metric. Every hop of the route then generates links, and each fibre channel serves the hops of all requests that cross it in first-in, first-out order, so requests that share a link compete for it. As soon as two adjacent segments are ready, the node between them swaps them, and the result is known after the classical signal has travelled the longer segment. A pair that spans the whole route is decohered for the time it waited, purified if requested, and delivered if its fidelity reaches the minimum. Callbacks report every delivered pair and every finished request to the other components.

\begin{algorithm}[t]
\caption{Entanglement distribution for one request on the simulation clock}\label{alg:ent}
\scriptsize
\begin{qputalgorithmic}[1]
\Require request $r$ from $a$ to $b$ for $P$ pairs; metric $\mu$; cutoff $\tau_c$; minimum fidelity $F_{\min}$; purification rounds $R$
\State $\pi \gets$ \Call{Dijkstra}{$a, b, \mu$}; $h \gets$ number of hops of $\pi$; queue link generation on every hop \Comment{event \texttt{START\_REQUEST}}
\Loop{ on each event of $r$}
  \If{\texttt{LINK\_HERALDED} on hop $k$} \State segment $[k,k]$ with source fidelity; schedule \texttt{CUTOFF} after $\tau_c$
  \ElsIf{\texttt{SWAP\_DONE} for segments $A, B$}
    \State \textbf{with} the swap success probability: merge $A, B$ with $F$ from Equation~\eqref{eq:swap} after decoherence; schedule \texttt{CUTOFF}
    \State \textbf{otherwise}: free the hops of $A$ and $B$ and queue link generation on them again
  \ElsIf{\texttt{CUTOFF} of an idle segment} \State discard it; queue link generation on its hops again
  \EndIf
  \For{each pair of adjacent free segments $A, B$} \State schedule \texttt{SWAP\_DONE} after the classical delay of the longer one \EndFor
  \If{one segment spans $\pi$} \State decohere it; add it to purification level 0; queue link generation on every hop
     \State \textbf{while} a level $k < R$ holds two pairs: purify them by BBPSSW into level $k+1$ (event \texttt{PURIFY\_DONE})
     \State a pair at level $R$ with $F \ge F_{\min}$ is delivered; \textbf{if} $P$ pairs are delivered \textbf{then} finish $r$
  \EndIf
\EndLoop
\end{qputalgorithmic}
\end{algorithm}

\textbf{Algorithm analysis.} Routing a request takes $O((|V|+|E|)\log|V|)$ time for a network with $|V|$ nodes and $|E|$ links. Without cutoffs and swap failures, one end-to-end pair over $h$ hops needs $h$ heralding events and $h-1$ swap events, whatever the loss of the fibre, because the attempts of a link are sampled at once. Each event scans the $h$ segments of the route for adjacent pairs, so the work per delivered pair is $O(h^2)$ in the worst case and the memory per request is $O(h)$. Cutoffs and failed swaps multiply the number of events by the expected number of regenerations, which the simulation reports for every request.

\subsubsection{Quantum communication}\label{sec:comm}

\begin{figure}[t]
\centering
\includegraphics[width=0.92\textwidth]{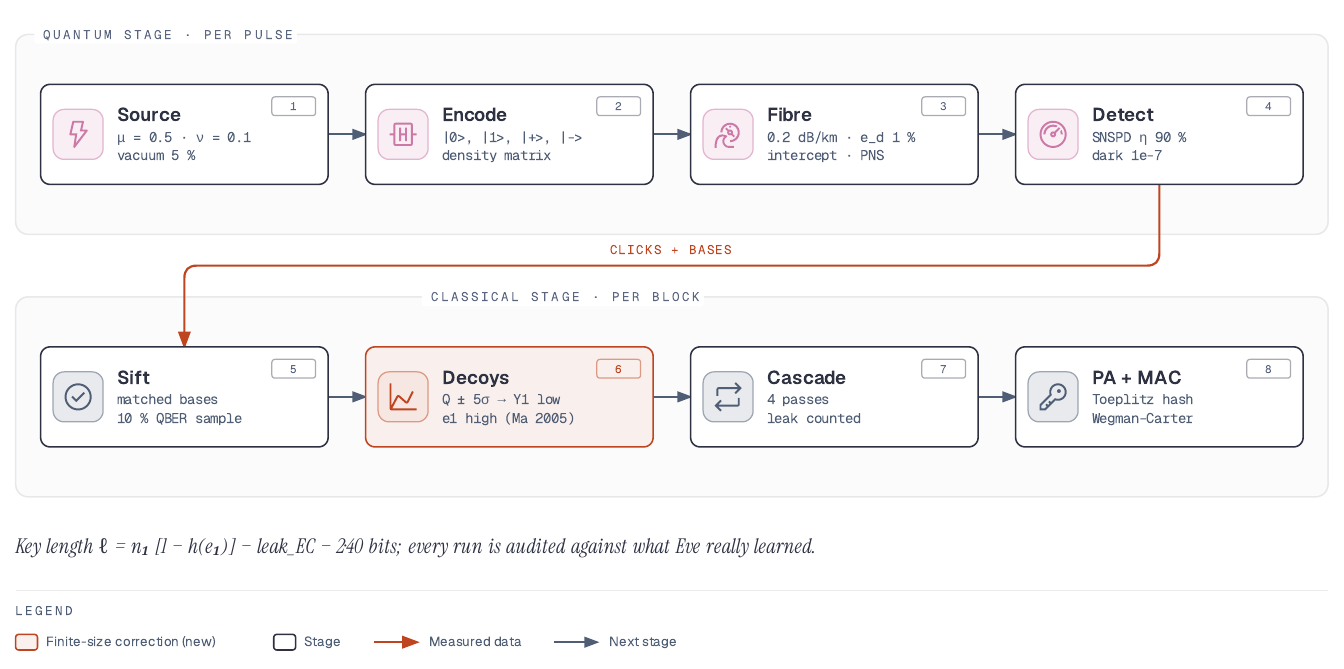}
\caption{Photon-level BB84 in \iq{}. The quantum stage runs per pulse: source intensities, encoding as a density matrix, fibre with loss, misalignment and attacks, and detection. The classical stage runs per block: sifting, finite-size decoy estimation, Cascade, and privacy amplification with Wegman-Carter authentication.}
\label{fig:bb84}
\end{figure}

Quantum communication is the part where \iq{} departs most from prior toolkits. \iq{} emulates protocols qubit by qubit on an exact density-matrix engine, and it models BB84 down to single photons (Figure~\ref{fig:bb84}). Alice sends weak coherent pulses with signal, decoy and vacuum intensities. The fibre adds loss, misalignment and dark counts, and an eavesdropper may intercept and resend any fraction of the photons or split multi-photon pulses and keep one photon (photon-number splitting, PNS). Bob measures in random bases with a finite detector efficiency. Post-processing then sifts the key, estimates the single-photon yield $Y_1$ and error $e_1$ from the decoy statistics, corrects errors with Cascade, verifies the key and shortens it by Toeplitz hashing. The final key has length
\begin{equation}
\ell = n_1\bigl[1 - h(e_1)\bigr] - \lambda_{\mathrm{EC}} - \lambda_{\mathrm{MAC}},
\label{eq:keylength}
\end{equation}
where $n_1$ is the estimated number of single-photon bits, $h$ the binary entropy, $\lambda_{\mathrm{EC}}$ the bits disclosed by Cascade and $\lambda_{\mathrm{MAC}}$ the key spent on authentication. The decoy estimates bound every measured gain by five standard deviations, so they stay conservative when counts are low, in line with finite-size analyses of decoy-state BB84~\cite{wiesemann2026decoy,mizutani2026decoy}.

On the same engine, \iq{} emulates E91 with a Clauser-Horne-Shimony-Holt (CHSH) test, whose violation $S > 2$ certifies the source and gives a device-independent key fraction~\cite{nadlinger2022experimental,zhang2022device}. It also emulates teleportation, superdense coding and entanglement swapping with the pairs that the network delivers, entity authentication with quantum states, quantum-readout PUFs~\cite{arapinis2021qpuf} and Wiesner quantum money~\cite{schiansky2023payments}. Each experiment reports its measured quantities next to their exact values, so a user can see where an implementation departs from theory.

\subsubsection{Ground-truth security audit and QKD links on the clock}\label{sec:audit}

\begin{figure}[t]
\centering
\includegraphics[width=0.88\textwidth]{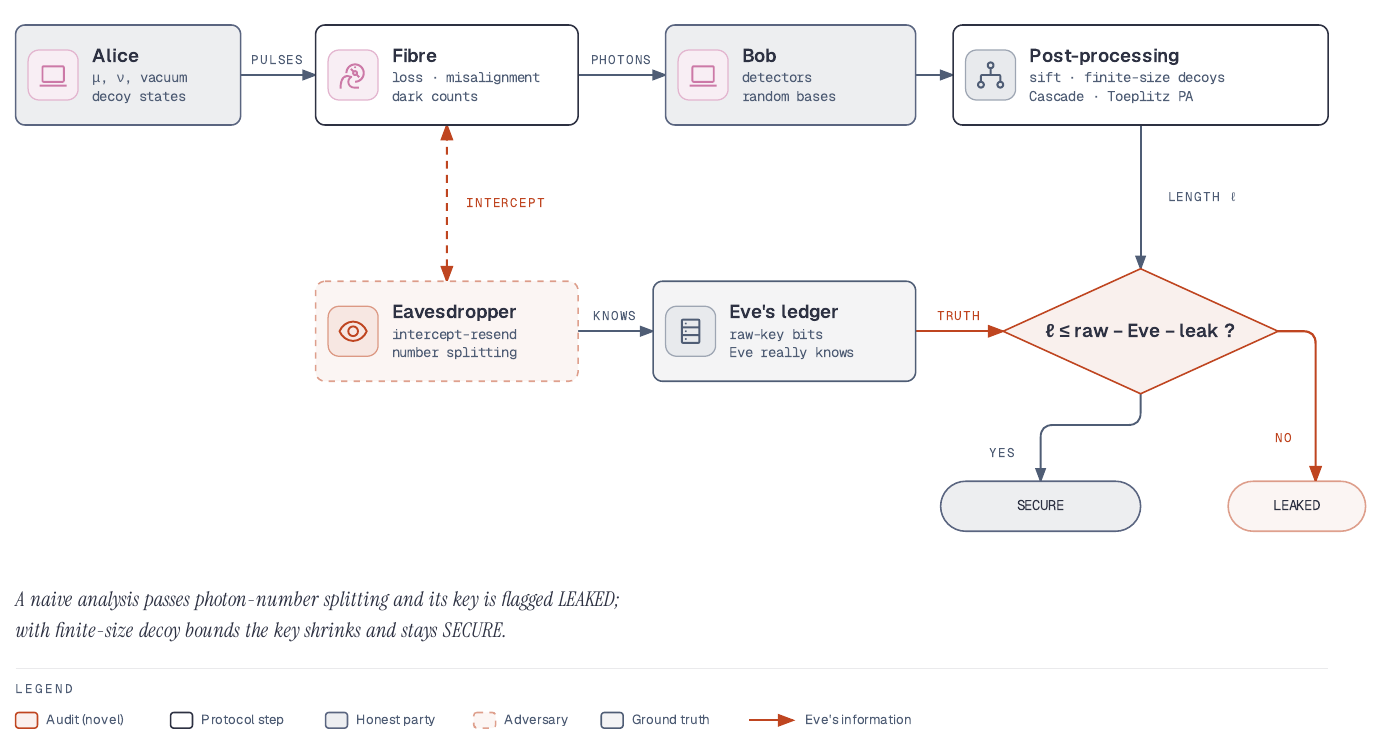}
\caption{The ground-truth audit. The emulator records which raw-key bits the eavesdropper really knows. A final key of length $\ell$ is SECURE if $\ell$ does not exceed the raw bits that Eve does not know minus the bits disclosed during error correction, and LEAKED otherwise.}
\label{fig:audit}
\end{figure}

A QKD analysis estimates how much the eavesdropper knows and turns the estimate into a key length. An experiment cannot check this estimate. An emulator can, because it records, for every raw-key bit, whether Eve learned it. Let $n$ be the number of raw-key bits, $n_E$ the bits that Eve knows and $\lambda$ the bits disclosed during error correction. The audit (Figure~\ref{fig:audit}) declares a final key of length $\ell$
\begin{equation}
\text{SECURE if } \ell \le n - n_E - \lambda, \qquad \text{LEAKED otherwise.}
\label{eq:audit}
\end{equation}
Equation~\eqref{eq:audit} is the leftover-hash bound on the key that privacy amplification can extract~\cite{portmann2022security}, without its security-parameter term and with Eve's knowledge counted bit by bit. It is a necessary condition for security. A LEAKED verdict therefore proves that the analysis accepted a key that Eve partly knows. A SECURE verdict means that the audit found no leak under the modelled attacks, which give Eve either full knowledge of a bit or none; it is not a proof of composable security. The audit turned on our own first implementation and found a defect: its asymptotic decoy estimators over-estimated the single-photon fraction at long distances, where counts are low. This finding led to the finite-size bounds of Section~\ref{sec:comm}.

QKD links also live on the clock (Algorithm~\ref{alg:qkd}). A link entity runs BB84 blocks continuously, adds the distilled key to a pool and subtracts the key spent on Wegman-Carter authentication of its public discussion. Consumers request key from the pool, for example to encrypt a transfer between datacenters with a one-time pad and authenticate it, and a transfer waits until enough key exists. An attack raises the error rate, blocks abort, the pool drains and the workload waits. Key rate and attacks thus become metrics of the workload, such as waiting time and makespan.

\begin{algorithm}[t]
\caption{A QKD link entity on the simulation clock}\label{alg:qkd}
\scriptsize
\begin{qputalgorithmic}[1]
\Require block of $N$ pulses every $\Delta$ seconds; eavesdropper active in $[t_a, t_e]$; authentication cost $a$ bits per block
\State $K \gets 0$; $Q \gets$ empty first-in, first-out queue of key requests
\Loop{ every $\Delta$ seconds at time $t$ (event \texttt{BLOCK\_DONE})}
  \State run BB84 on $N$ pulses, with Eve if $[t-\Delta, t] \cap [t_a, t_e] \neq \emptyset$
  \If{the block is accepted} \State $K \gets K + \ell - a$ \Comment{$\ell$ from Equation~\eqref{eq:keylength}}
  \Else \State record the block as aborted \EndIf
  \While{$Q$ is not empty \textbf{and} $K \ge$ size of the first request}
     \State remove the first request $r$ from $Q$; $K \gets K - r.\mathit{bits}$; grant the key to $r$ at time $t$
  \EndWhile
\EndLoop
\end{qputalgorithmic}
\end{algorithm}

\textbf{Algorithm analysis.} The quantum stage of a block processes each of its $N$ pulses once, so it takes $O(N)$ time, and the audit adds one comparison per raw-key bit. The link schedules one event per block, independent of $N$, and grants each queued request in $O(1)$ time, so a link that runs for a horizon $H$ adds $O(H/\Delta)$ events to the clock. The block size $N$ and the period $\Delta$ therefore trade the statistical quality of each block against the time resolution of the key supply.

\subsection{Fault-Tolerance}\label{sec:ft}

\begin{figure}[t]
\centering
\includegraphics[width=0.92\textwidth]{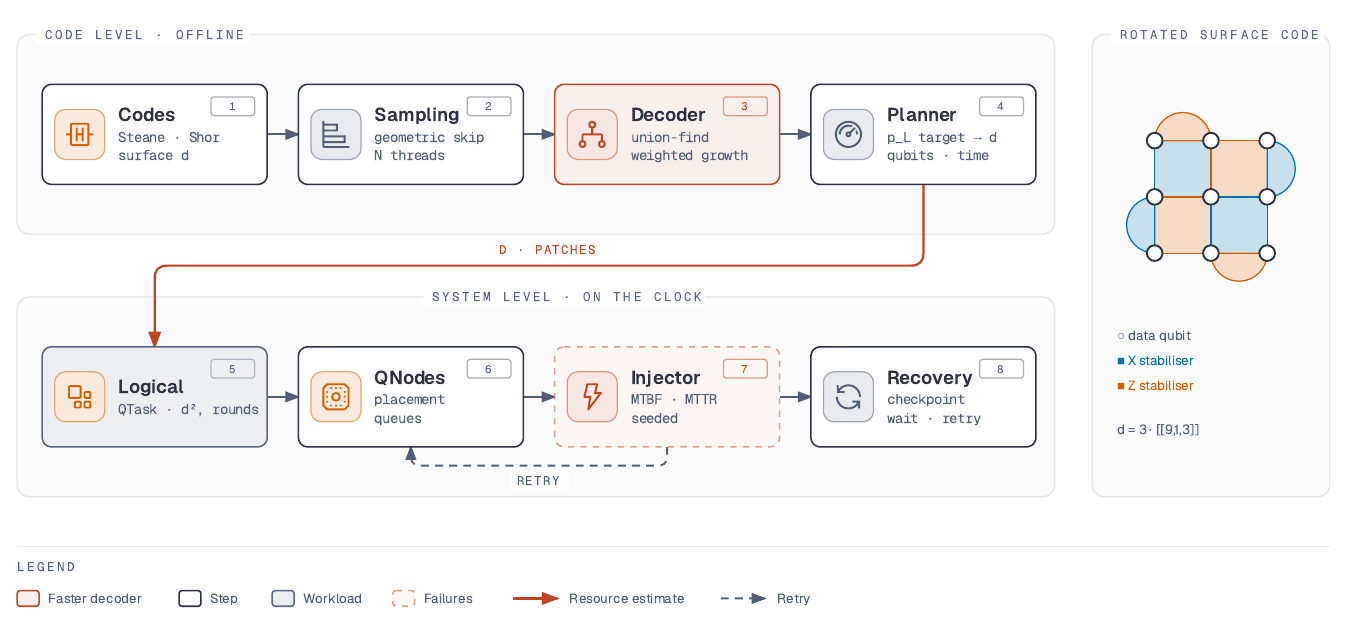}
\caption{Error correction and fault tolerance in \iq{}. At the code level, codes are sampled by geometric skipping on several threads and decoded by union-find; the planner turns a target logical error into a distance, patches and physical qubits. At the system level, logical QTasks are placed on QNodes whose failures are injected on the clock and recovered by retries or checkpoints.}
\label{fig:ftqec}
\end{figure}

QPUs go offline when their calibration drifts, their cryostat warms up or their control electronics stop, and a QTask that is running on such a QPU loses its work. The Fault-Tolerance component models such events at two levels: failures and recovery of QTasks at the system level, and error-corrected logical workloads with their codes at the code level (Figure~\ref{fig:ftqec}).

\textbf{Failure injection.} A \texttt{FaultInjector} entity takes QNodes down and brings them back on the clock. The times between failures and the times to repair follow exponential or Weibull distributions with a given mean time between failures (MTBF) and mean time to repair (MTTR), or the user lists outages at fixed times. A failure returns every QTask that the QNode was running or queuing to its broker, with the fraction of the QTask that had finished.

\begin{figure}[t]
\centering
\includegraphics[width=0.86\textwidth]{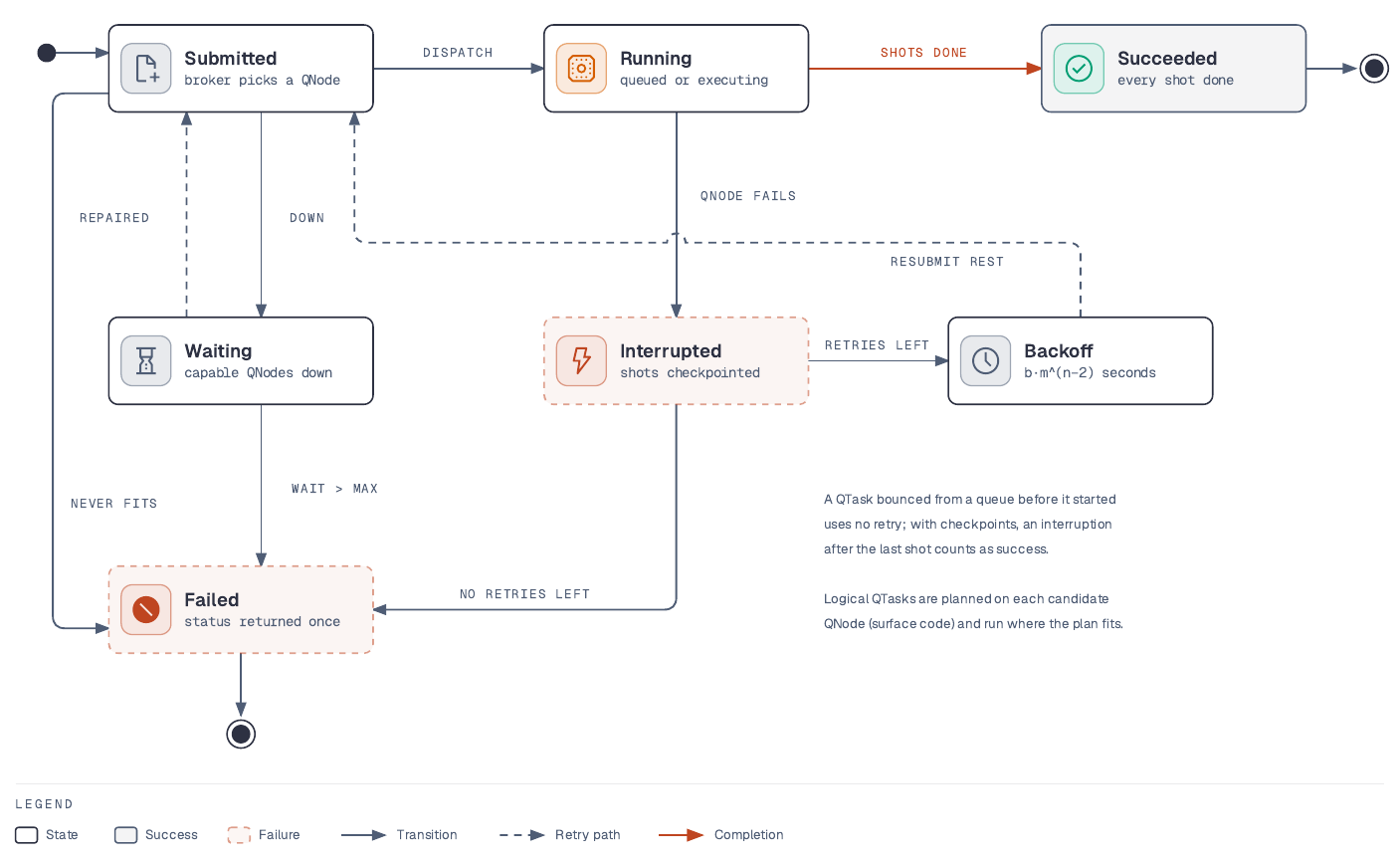}
\caption{Life cycle of a QTask under the fault-tolerant broker. An interrupted QTask keeps its checkpointed shots and returns to the broker after an exponential backoff; it waits while no capable QNode is up, and it fails when its retries or its wait run out.}
\label{fig:lifecycle}
\end{figure}

\textbf{Recovery.} A \texttt{FaultTolerantQBroker} applies a recovery policy to every interrupted QTask (Algorithm~\ref{alg:recovery} and Figure~\ref{fig:lifecycle}). The policy sets a retry limit, an exponential backoff, an optional shot-level checkpoint, a maximum wait for repair and whether to avoid the QNode that just failed. With checkpoints, the shots that finished before the failure are kept, and only the remaining shots are retried. A QTask that was still waiting in a queue when its QNode failed never started, so moving it costs no retry. When no capable QNode is up, the QTask waits and is dispatched again after the backoff, and it fails only when the wait exceeds the limit. The broker selects among the operational QNodes by one of four rules: first fit, least loaded, lowest physical error, or fastest. The least-loaded rule counts the QTasks that it has dispatched but that have not yet returned, because QTasks dispatched at the same instant would otherwise all see an empty QNode. Every QTask records its attempts, its failures, the shots it kept and the QPU time that the failures wasted.

\begin{algorithm}[t]
\caption{Dispatch and recovery of a QTask by the fault-tolerant broker}\label{alg:recovery}
\scriptsize
\begin{qputalgorithmic}[1]
\Require QTask $q$ with $S$ shots; QNodes $\mathcal{N}$; policy with retry limit $r_{\max}$, backoff $b$ and multiplier $m$, checkpointing, wait limit $w_{\max}$; selection rule $\sigma$
\Procedure{Dispatch}{attempt $a$ of $q$}
  \State $C \gets \{n \in \mathcal{N} : n$ can ever run $a\}$ \Comment{qubits, gate set and mapping; a feasible plan for a logical QTask}
  \If{$C = \emptyset$} \State fail $q$ (insufficient qubits); \Return \EndIf
  \State $U \gets$ operational QNodes in $C$, without the QNode that failed last if $|U| > 1$
  \If{$U = \emptyset$} \State \textbf{if} $q$ has waited longer than $w_{\max}$ \textbf{then} fail $q$ \textbf{else} retry \Call{Dispatch}{$a$} after $\max(1, b)$ seconds
  \Else \State send $a$ to $\arg\min_{n \in U} \sigma(n, a)$; $k \gets k + 1$ \Comment{$k$: attempts so far}
  \EndIf
\EndProcedure
\Procedure{OnReturn}{attempt $a$}
  \If{$a$ succeeded} \State add its shots to the done shots of $q$; complete $q$; \Return \EndIf
  \State $\rho \gets$ fraction of $a$ that had run; kept $\gets \lfloor \rho \cdot a.\mathit{shots} \rfloor$ with checkpoints, otherwise 0
  \State add kept to the done shots and the lost run time of $a$ to the wasted QPU time of $q$
  \If{no shots remain} \State complete $q$
  \ElsIf{$\rho > 0$ \textbf{and} the retries of $q$ exceed $r_{\max}$} \State fail $q$
  \Else \State \Call{Dispatch}{continuation of $q$ with the remaining shots} after $b \cdot m^{k-1}$ seconds
  \EndIf
\EndProcedure
\end{qputalgorithmic}
\end{algorithm}

\textbf{Logical workloads.} A \texttt{LogicalQTask} describes an error-corrected workload by its logical qubits, depth, T gates and target error. A planner sizes it for the rotated surface code. The logical error per patch and round follows
\begin{equation}
p_L = 0.1\,\left(\frac{p}{p_{\mathrm{th}}}\right)^{(d+1)/2}, \qquad p_{\mathrm{th}} = 1\,\%,
\label{eq:pl}
\end{equation}
for physical error $p$ and distance $d$, which matches the exponential suppression seen on hardware~\cite{google2023suppressing,google2025below}. The planner picks the smallest distance that meets the error budget of the workload, lays out tiles of $2d^2$ physical qubits and sizes 15-to-1 magic-state distillation for the T gates, in the style of lattice-surgery resource estimates~\cite{gidney2021factor}. The broker places a logical QTask only on a QNode that has enough physical qubits for its plan, and the run time of the plan becomes the duration of the QTask, so logical workloads queue, fail and recover like any other QTask.

\textbf{Code-level engine.} Below the system level, \iq{} samples CSS codes (repetition, Steane, Shor and rotated surface codes) and decodes their syndromes with a weighted union-find decoder~\cite{delfosse2021almost} or a lookup table. The sampler draws errors by geometric skipping, which jumps directly to the next faulty qubit instead of testing every qubit, and it cuts the trials into fixed blocks with fixed seeds, so the failure counts are identical on any number of threads.

\textbf{Algorithm analysis.} A dispatch scans the $|N|$ QNodes once and evaluates $\sigma$ on the operational ones, so it takes $O(|N|)$ time. For a logical QTask, the broker also evaluates the surface-code plan on each QNode, which adds a cost per QNode that depends on the workload but not on the number of QTasks. A return takes $O(1)$ time. Every started attempt after the first consumes a retry, so a QTask is dispatched at most $r_{\max}+1$ times once it has started, plus the dispatches that follow a wait for repair, which the wait limit bounds. The broker keeps one record per QTask, so its memory grows linearly with the workload.

\subsection{Scenarios, reports and Studio}\label{sec:scenario}

\begin{figure}[t]
\centering
\includegraphics[width=0.49\textwidth]{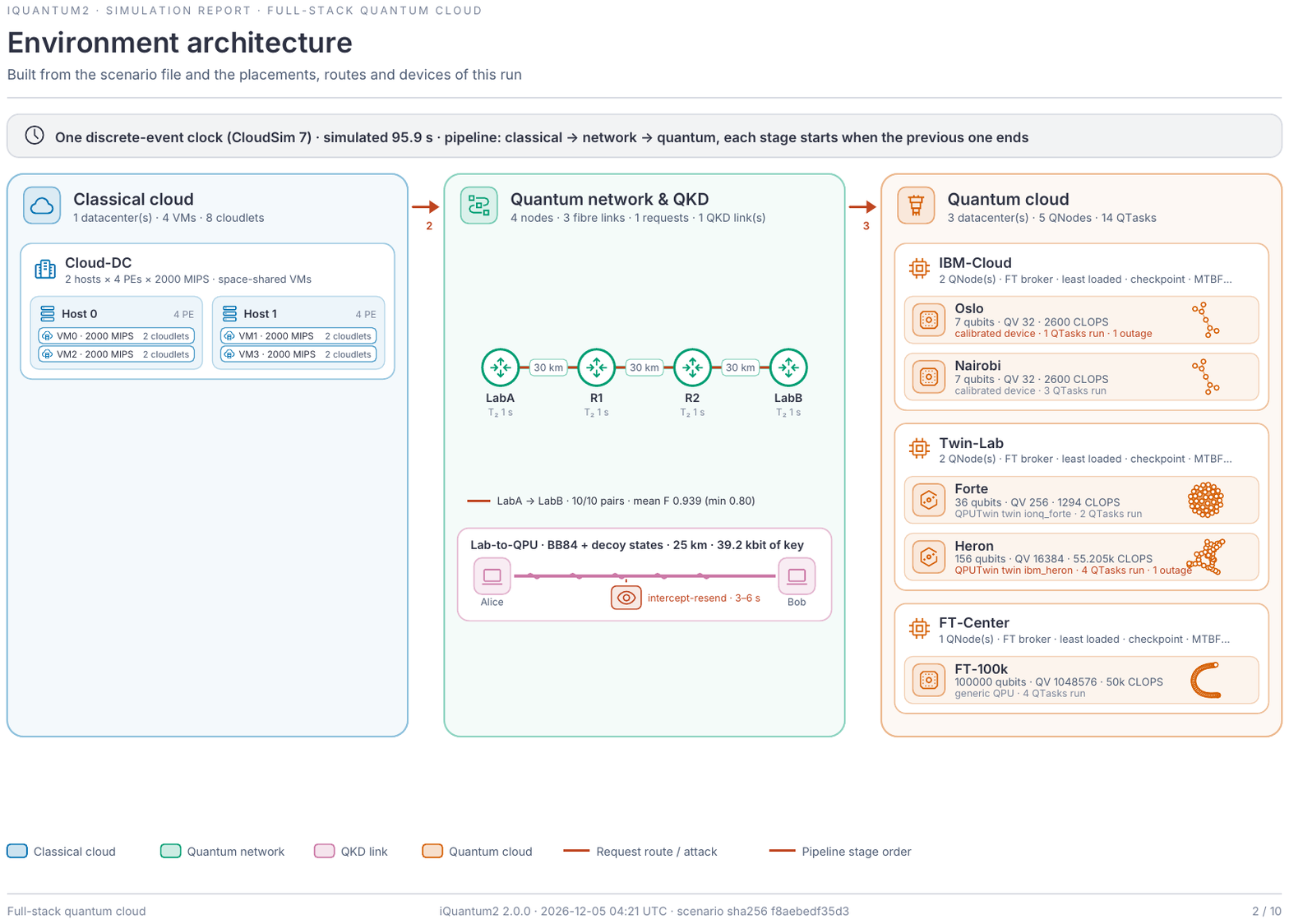}\hfill
\includegraphics[width=0.49\textwidth]{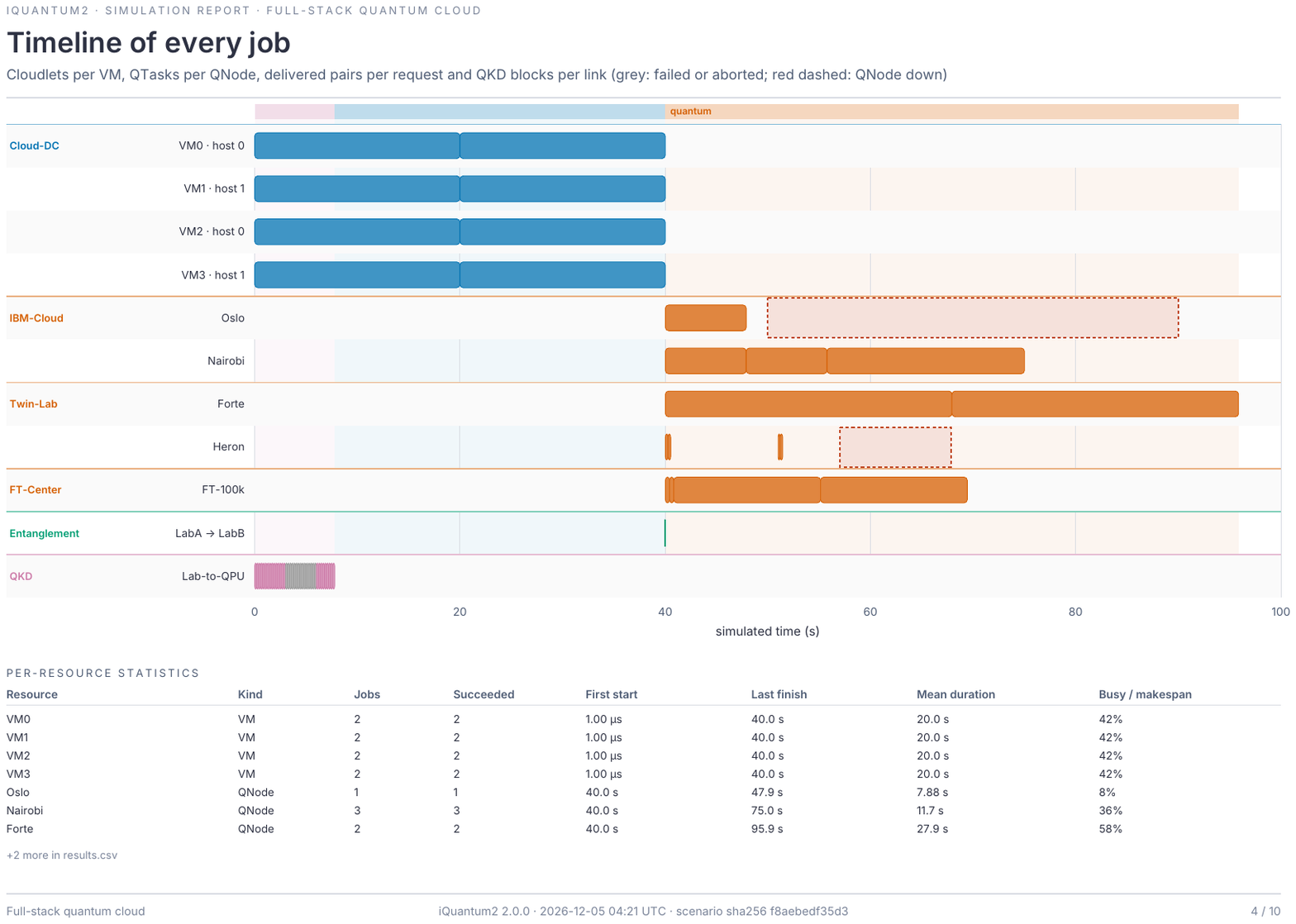}
\caption{Two pages of the report of the full-stack scenario. Left: the architecture of the environment, with the classical datacenter, the repeater network and QKD link, and the QNodes with their coupling maps. Right: the timeline of every VM, QNode, request and QKD link, with the two QNode outages marked.}
\label{fig:report-pages}
\end{figure}

\begin{figure}[t]
\centering
\includegraphics[width=0.49\textwidth]{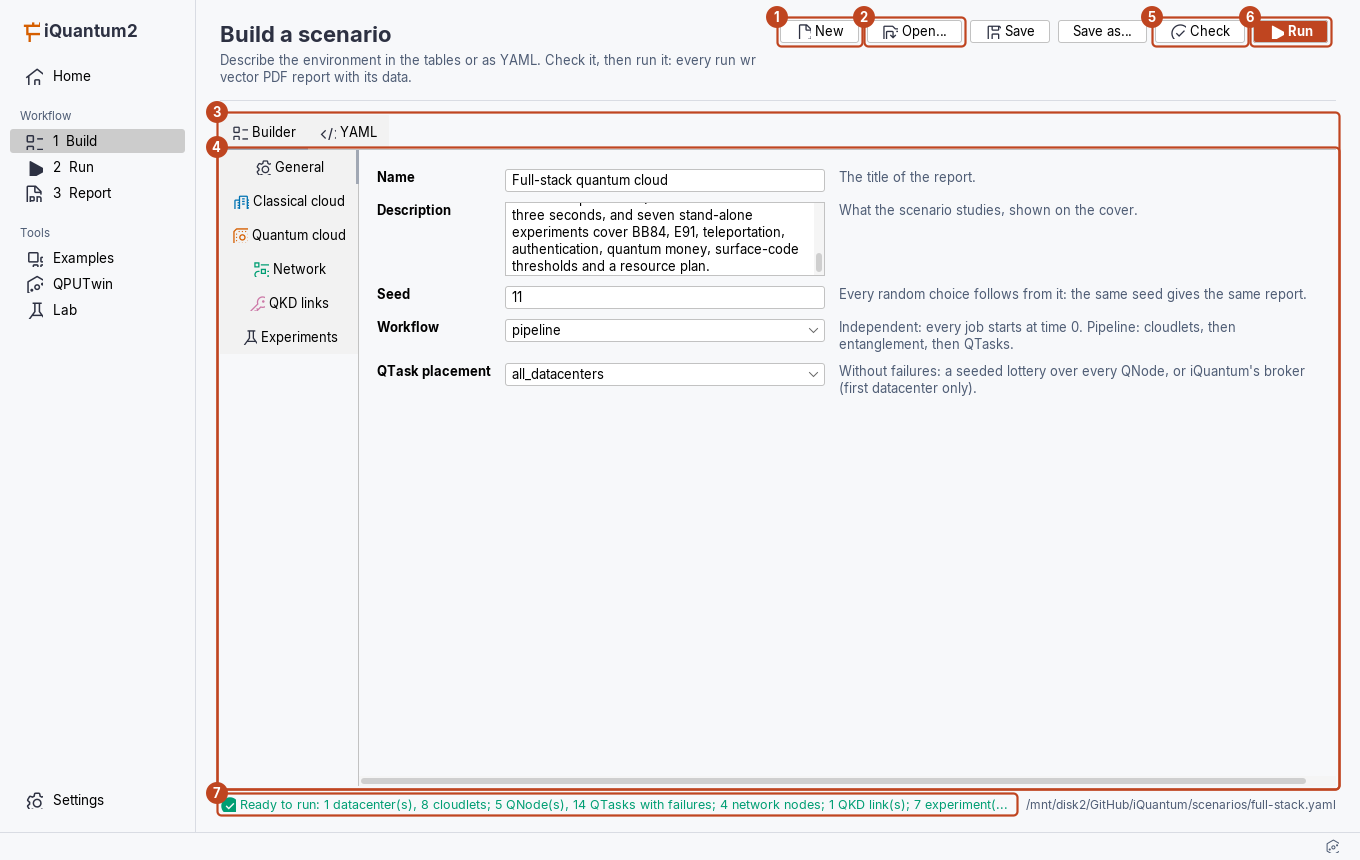}\hfill
\includegraphics[width=0.49\textwidth]{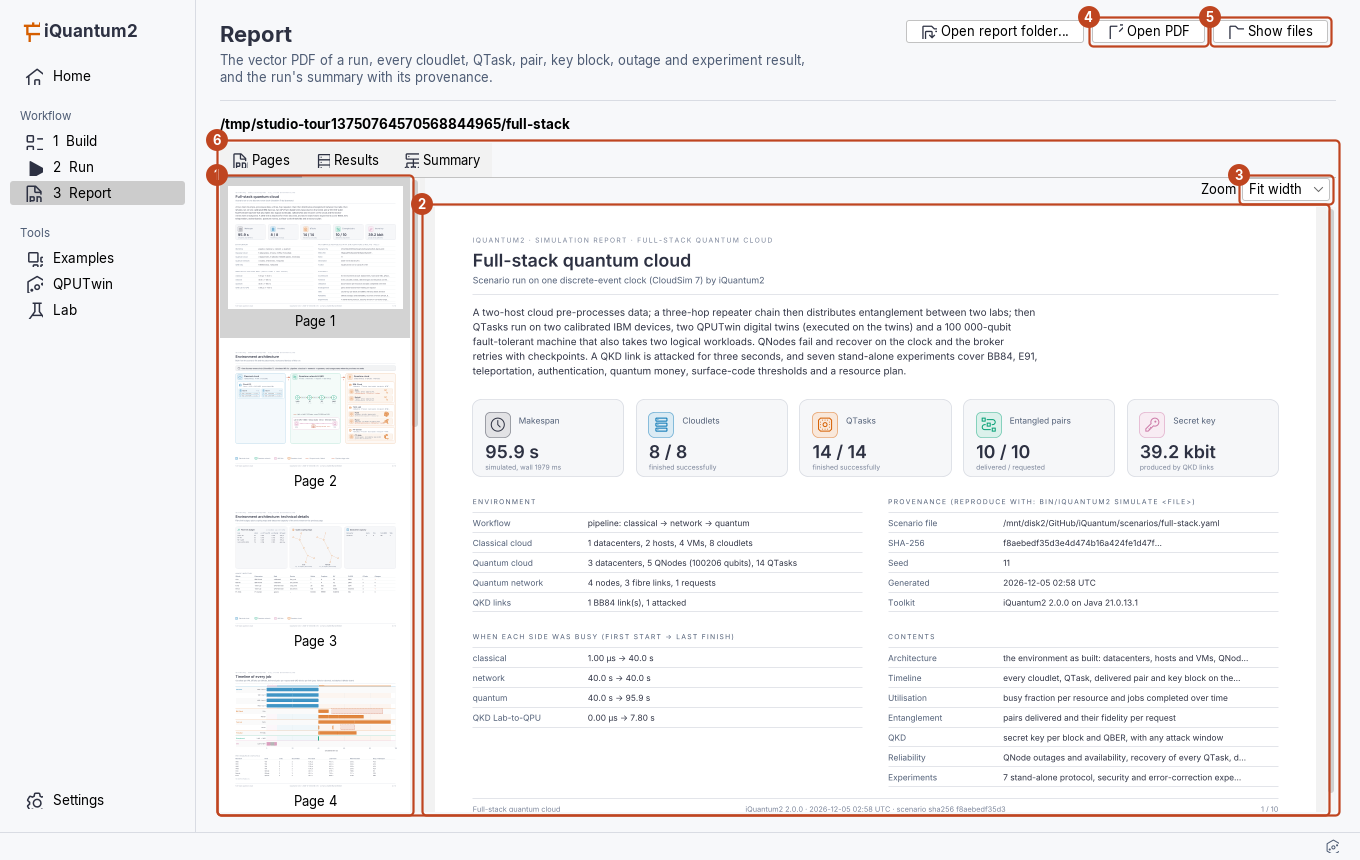}
\caption{iQuantum2 Studio. Left: a scenario in the builder, with its sections and the validation status. Right: the report of a run, with page thumbnails, the vector page and the tabs for results and summary.}
\label{fig:studio}
\end{figure}

Studies built with \iq{} should be easy for others to check and repeat. A scenario file describes a whole environment in YAML or JSON (Table~\ref{tab:scenario}). The loader validates every key against a schema, and an unknown key is an error that names its exact path and the keys allowed there, so a typing error cannot silently change a study. One command, \texttt{iquantum2 simulate}, runs the scenario and writes a report: the architecture of the environment (hosts and VMs, devices with their coupling maps, entanglement routes and the fibre link budget), a timeline of every job, utilisation, network, QKD and reliability results, and the experiments (Figure~\ref{fig:report-pages}). The pages are written as SVG and as one vector PDF, with a CSV file of every result row and a JSON summary that records the SHA-256 hash of the scenario, the seed and the versions used. iQuantum2 Studio (Figure~\ref{fig:studio}) puts the whole toolkit behind one window for users who do not write Java.

\begin{table}[t]
\caption{Sections of a scenario file and what they declare.}
\label{tab:scenario}
\centering
\footnotesize
\rowcolors{2}{QPUTwinStripe}{white}
\begin{tabular}{@{}l p{12.2cm}@{}}
\toprule
\rowcolor{QPUTwinHeader}
\textbf{Section} & \textbf{Contents} \\
\midrule
top level & \texttt{name}, \texttt{description}, \texttt{seed}, \texttt{workflow} (\texttt{independent} or \texttt{pipeline}) \\
\texttt{classical} & datacenters (hosts, PEs, MIPS, RAM), groups of identical VMs and of identical cloudlets \\
\texttt{quantum} & datacenters with QNodes (a calibrated IBM device, a QPUTwin twin or a generic QPU); QTasks as circuits, OpenQASM programs or logical workloads; placement policy \\
\texttt{quantum.faults} & failure model, MTBF, MTTR, scheduled outages, recovery policy, retry limit, QNode selection \\
\texttt{network} & nodes with memory coherence times, fibre links, requests with pairs, minimum fidelity, cutoff and purification \\
\texttt{qkd} & BB84 links with length, pulses per block, block period, horizon and an eavesdropper (strategy, fraction, window) \\
\texttt{experiments} & BB84, E91, teleportation, superdense coding, swapping, authentication, PUF, money, QEC rates, surface-code plans, CHSH on twins \\
\bottomrule
\end{tabular}
\end{table}

\subsection{Implementation}\label{sec:implementation}

\begin{figure}[t]
\centering
\includegraphics[width=\textwidth]{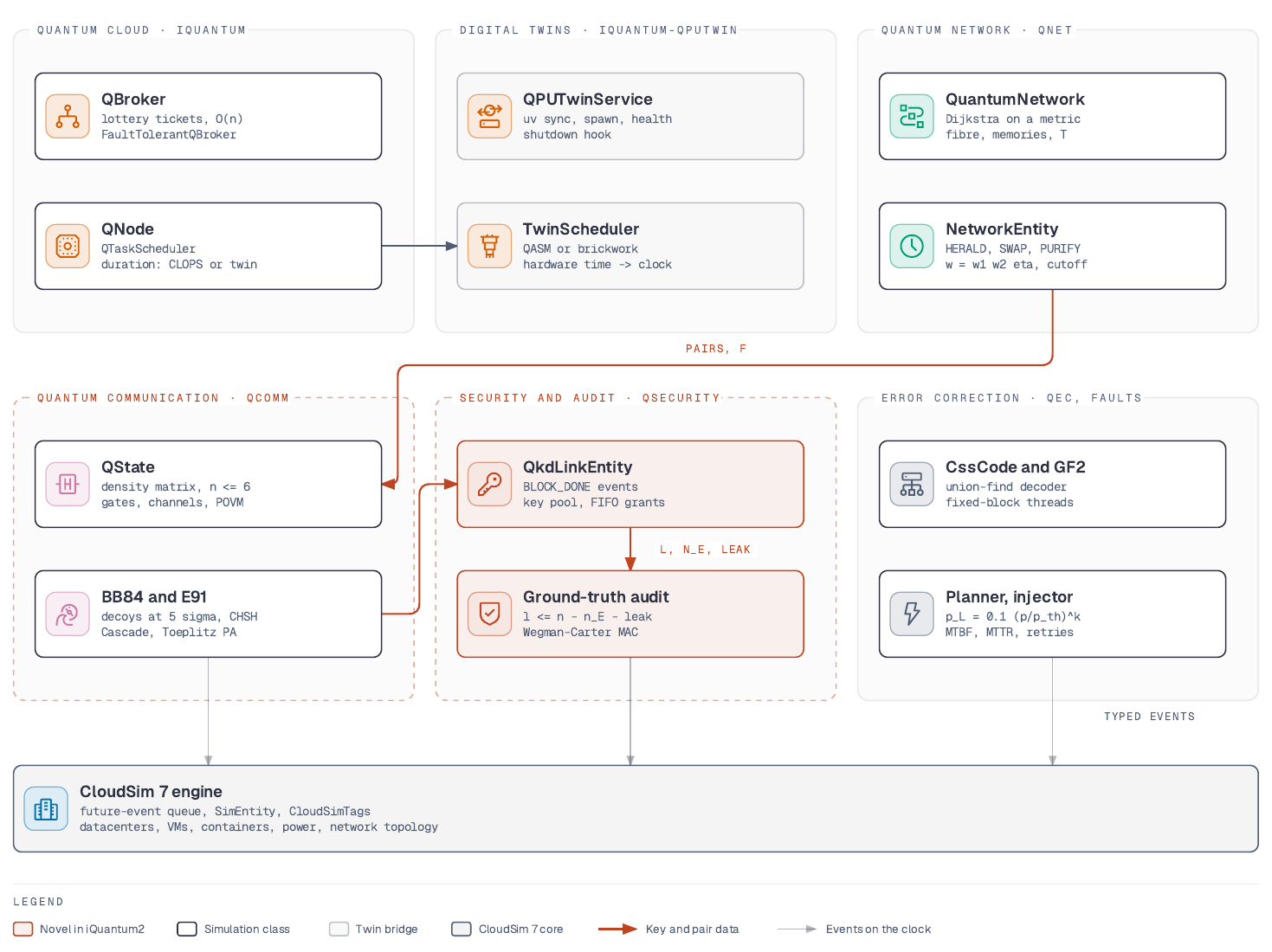}
\caption{Packages and core classes of \iq{}. Six packages of quantum-specific classes sit on the CloudSim~7 engine. Network pairs feed the communication engine, BB84 blocks feed the QKD link and its audit, and every package schedules typed events on the single future-event queue.}
\label{fig:classes}
\end{figure}

\iq{} is written in Java~21 and built with Maven as a reactor of seven modules (Table~\ref{tab:modules}). Figure~\ref{fig:classes} shows the packages and their core classes. Every stateful class is a CloudSim \texttt{SimEntity}, and every interaction between packages is a typed event on the one future-event queue.

\begin{table}[t]
\caption{Modules of \iq{}, their main packages and their size in non-comment, non-blank lines of Java.}
\label{tab:modules}
\centering
\footnotesize
\rowcolors{2}{QPUTwinStripe}{white}
\begin{tabular}{@{}l p{10.4cm} r@{}}
\toprule
\rowcolor{QPUTwinHeader}
\textbf{Module} & \textbf{Contents} & \textbf{Lines} \\
\midrule
\texttt{cloudsim} & CloudSim~7.0.1: core engine, containers, network, power, geolocation, web workloads & 20\,383 \\
\texttt{cloudsim-examples} & the 83 examples of CloudSim~7, unchanged & 8\,929 \\
\texttt{iquantum} & quantum cloud (brokers, datacenters, QNodes, schedulers, gateways); \texttt{qnet} (856), \texttt{qcomm} (1\,187), \texttt{qsecurity} (203), \texttt{qec} (961), \texttt{faulttolerance} (595); \texttt{hybrid} & 9\,296 \\
\texttt{iquantum-qputwin} & QPUTwin client, twin QNodes, execution scheduler, bundled service & 1\,234 \\
\texttt{iquantum-report} & scenario loader and runner, experiments, graphics engine, PDF renderer & 3\,437 \\
\texttt{iquantum-gui} & iQuantum2 Studio desktop application & 3\,759 \\
\texttt{iquantum-examples} & launcher and the 31 examples of iQuantum and \iq{} & 3\,500 \\
\bottomrule
\end{tabular}
\end{table}

\textbf{Simulation core.} The \texttt{core} package registers the quantum entities with CloudSim and defines the quantum event tags. Each new entity adds its own tags: \texttt{QuantumNetworkEntity} handles \texttt{START\_REQUEST}, \texttt{LINK\_HERALDED}, \texttt{SWAP\_DONE}, \texttt{PURIFY\_DONE}, \texttt{CUTOFF} and \texttt{DEADLINE}, and \texttt{QkdLinkEntity} handles \texttt{BLOCK\_DONE} and \texttt{SET\_EAVESDROPPER}. The \texttt{HybridSimulation} builder creates the entities of each component, installs the completion callbacks, runs the clock and collects one result record. Every run starts from a reset engine state (an empty topology and the default minimum event gap), so many simulations can run in one Java virtual machine (JVM).

\begin{figure}[t]
\centering
\includegraphics[width=0.78\textwidth]{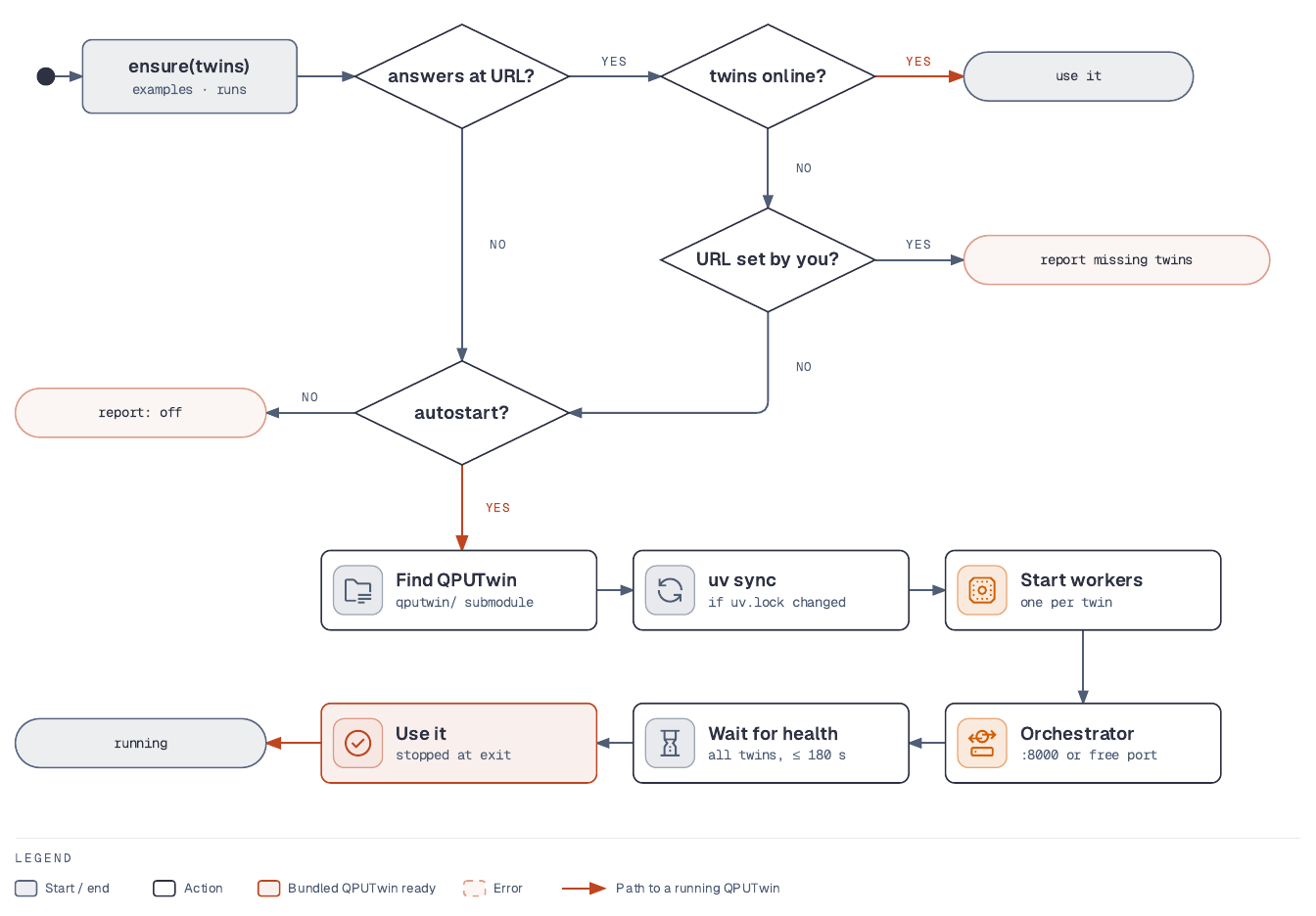}
\caption{How \iq{} obtains running twins. If no twin service answers at the configured address, the bundled QPUTwin is synchronised, its workers and orchestrator are started on free ports, and the run continues once every twin reports healthy.}
\label{fig:service}
\end{figure}

\textbf{Multi-architecture bridge.} \texttt{QNodeSelectionLottery} implements Equation~\eqref{eq:tickets} with its legacy mode. \texttt{QTaskDurationModel} offers the CLOPS model of iQuantum, a model that reads a duration attribute, and their composition. \texttt{QPUTwinExecutionScheduler} implements Algorithm~\ref{alg:twin} over HTTP with JSON (Gson). \texttt{QPUTwinService} manages the bundled twins as child processes (Figure~\ref{fig:service}). It synchronises their Python environment with \texttt{uv} only when the SHA-256 of the lock file changes, starts one worker per twin and an orchestrator on free local ports, polls their health for up to 180\,s and stops them from a JVM shutdown hook, so a twin-backed study needs no manual set-up.

\textbf{Networking engine.} \texttt{QState} stores the density matrix of up to six qubits as complex arrays of size $2^n \times 2^n$, with qubit $q$ as bit $q$ of the basis index, and applies gates, noise channels and projective measurements with sampled outcomes. \texttt{OpticalChannel} applies loss, misalignment and dark counts, and \texttt{Eavesdropper} implements intercept-resend and PNS attacks. \texttt{BB84} runs the photon-level protocol and records Eve's knowledge per raw-key bit, which is the input of the audit. \texttt{PostProcessing} implements Cascade with four passes and Toeplitz hashing, a 2-universal family to which the leftover hash lemma applies. \texttt{WegmanCarterMac} computes a polynomial universal hash over the prime field $\mathbb{F}_{2^{61}-1}$ and encrypts each tag with fresh key, which is why authenticated QKD can only grow a key that already exists. \texttt{E91} and \texttt{EntanglementApplications} implement the entanglement-based protocols, and the \texttt{qsecurity} package implements entity authentication, the quantum-readout PUF and Wiesner money.

\textbf{Fault-tolerance engine.} \texttt{GF2} provides linear algebra over GF(2) on bit-set rows for checks, syndromes and logical operators. \texttt{CssCode} and \texttt{CodeLibrary} define the codes, and \texttt{QecSimulator} samples and decodes them. \texttt{FaultInjector}, \texttt{FailureModel} and \texttt{RecoveryPolicy} drive QNode failures on the clock, and \texttt{FaultTolerantQBroker} implements Algorithm~\ref{alg:recovery}.

\textbf{Scenarios, reports and Studio.} \texttt{ScenarioLoader} parses YAML with SnakeYAML, rejects duplicate keys, checks each section against its allowed keys and builds an immutable scenario record. The runner turns this record into a \texttt{HybridSimulation}. The graphics engine draws each page as SVG with IBM Carbon icons, transcodes it to PDF with Apache FOP and merges the pages with PDFBox, with embedded fonts. Studio is a Swing application with the FlatLaf look and feel. It starts each run in a separate JVM, streams its output and renders the PDF pages with PDFBox.

\textbf{Build, tests and reproducibility.} One shaded archive holds all modules and 114 examples, and a Maven Wrapper and setup scripts for Linux, macOS and Windows install everything that is missing. The build runs 363 automated tests, including live tests against the twins and a headless tour that drives Studio through every screen and checks each step. Every experiment of Section~\ref{sec:evaluation} is a script with fixed seeds that writes its raw data, and one command reruns them all.

\section{Performance Evaluation}\label{sec:evaluation}

This section uses \iq{} to simulate three quantum computing environments, each chosen to exercise one of the new components. Case study~1 is a heterogeneous quantum cloud whose QPUs differ in architecture, and it exercises the Multi-Architecture component. Case study~2 connects QPUs by a repeater network and secures their data with QKD, and it exercises the Networking component. Case study~3 runs physical and logical QTasks on QPUs that fail, and it exercises the Fault-Tolerance component. For each case study, we describe the application model, the simulation environment, the models or policies that we compare, and the results. We then validate \iq{} as a successor of iQuantum and compare it with existing tools in accuracy, run time and memory.

\subsection{Experimental setup and metrics}\label{sec:setup}

All experiments ran on one laptop with an Intel Core i5-12450H processor (8 cores, 12 threads) and 16\,GB of memory, under OpenJDK~25.0.4 and Python~3.13. The compared tools were iQuantum~1.0~\cite{nguyen2024iquantum}, SeQUeNCe~1.3.1~\cite{wu2021sequence}, QuNetSim~0.1.3~\cite{diadamo2021qunetsim}, Stim~1.16.0~\cite{gidney2021stim}, PyMatching~2.4.0~\cite{higgott2025sparse} and Qiskit~2.6.2 with Qiskit Aer~0.18.4~\cite{javadiabhari2024qiskit}. NetSquid~\cite{coopmans2021netsquid} requires a registered licence, so we compare against its published result. Seeds are fixed, and every reported wall time is a median of repeated runs in fresh JVMs unless stated otherwise. The stochastic results of the case studies are means over independent seeds (50 for the recovery policies and the distributed circuit, 30 for the repeater chains, the QKD attacks and the secured workflow) with 95\,\% Student-$t$ confidence intervals; proportions have 95\,\% Wilson intervals, and policies that ran on the same seeds are also compared seed by seed with paired $t$-tests. Intervals of quantities measured from shots, such as a fidelity from counts, come from the binomial shot noise. All intervals are computed by one script from the raw rows, which ship with the benchmarks.

\begin{figure}[t]
\centering
\includegraphics[width=0.86\textwidth]{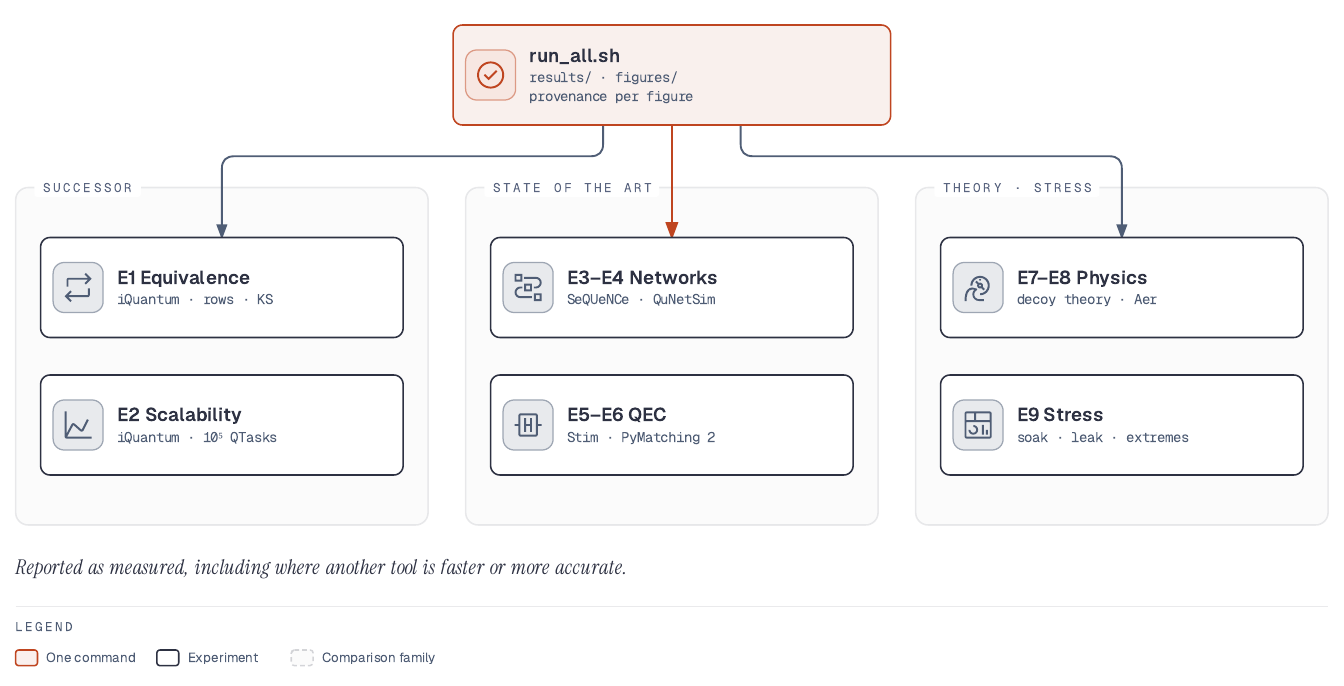}
\caption{Experiments E1 to E9 and the tool or theory that each one is compared with~\cite{nguyen2024iquantum,coopmans2021netsquid,wu2021sequence,diadamo2021qunetsim,gidney2021stim,higgott2025sparse,javadiabhari2024qiskit}.}
\label{fig:validation-map}
\end{figure}

The metrics are computed by the built-in features of \iq{}. The \emph{hardware time} of a QTask is the time that its QPU spends on it: Equation~\eqref{eq:clops} for the attribute model and the estimate returned by the twin for a twin QNode. The \emph{fidelity} of a QTask is the Hellinger fidelity between its measured counts and the ideal output distribution of its circuit. The \emph{makespan} of a workload is the time from its first submission to its last completion on the simulation clock. For networks, we report the rate of delivered pairs per second of simulated time and their mean fidelity. For QKD, we report the quantum bit error rate (QBER), the final key length of Equation~\eqref{eq:keylength} and the audit verdict of Equation~\eqref{eq:audit}. For fault tolerance, we report the fraction of QTasks that succeed and the \emph{wasted QPU time}, the run time of interrupted attempts that no checkpoint preserved. For the toolkit itself, we report wall time and peak heap. Table~\ref{tab:experiments} lists the comparisons with other tools and Figure~\ref{fig:validation-map} maps them to their references.

\begin{table}[t]
\caption{Comparisons with the state of the art and the section that reports each one.}
\label{tab:experiments}
\centering
\footnotesize
\rowcolors{2}{QPUTwinStripe}{white}
\begin{tabular}{@{}l l p{6.2cm} l@{}}
\toprule
\rowcolor{QPUTwinHeader}
\textbf{ID} & \textbf{Reference} & \textbf{Metric} & \textbf{Section} \\
\midrule
E1 & iQuantum~\cite{nguyen2024iquantum} & identical rows; makespan and allocation distributions & \ref{sec:rq1} \\
E1b & iQuantum~\cite{nguyen2024iquantum} & cloud-edge infrastructure on four workload sets & \ref{sec:rq1} \\
E10 & iQuantum model~\cite{nguyen2024iquantum}, QPUTwin~\cite{mondal2026qputwin} & hardware time and fidelity of 63 QTasks on seven twins & \ref{sec:cs1} \\
E2 & iQuantum~\cite{nguyen2024iquantum} & wall time and heap against QTasks and QNodes & \ref{sec:sota} \\
E3 & SeQUeNCe~\cite{wu2021sequence}, NetSquid~\cite{coopmans2021netsquid} & swap fidelity against a density matrix; time per pair & \ref{sec:sota} \\
E4 & QuNetSim~\cite{diadamo2021qunetsim} & protocol results against theory; runs per second & \ref{sec:sota} \\
E7 & decoy-state theory~\cite{cao2022evolution,wiesemann2026decoy} & gain, QBER, finite and asymptotic key against distance & \ref{sec:sota} \\
E8 & Qiskit Aer~\cite{javadiabhari2024qiskit} & CHSH value against misalignment & \ref{sec:sota} \\
E5, E6 & Stim~\cite{gidney2021stim}, PyMatching~2~\cite{higgott2025sparse} & logical error rates, thresholds, shots per second & \ref{sec:sota} \\
E9 & -- & heap, failures and determinism over 290 runs & \ref{sec:sota} \\
\bottomrule
\end{tabular}
\end{table}

\subsection{Case study 1: a multi-architecture quantum cloud}\label{sec:cs1}

A quantum cloud provider rarely owns one kind of QPU. Commercial services already offer trapped-ion and superconducting devices side by side, and a broker must decide where each QTask runs. The right choice depends on what the QTask needs. A wide circuit suffers on a sparse coupling map, a job with many shots pays the slow gates of a trapped-ion device many times, and a QTask that must return correct counts needs a device with low error. A broker that sees only quantum volume and CLOPS cannot weigh these factors, and a simulator that computes time from Equation~\eqref{eq:clops} cannot tell the broker that it is wrong. We therefore modelled a multi-architecture quantum cloud in \iq{} and measured how far the attribute model of iQuantum departs from twins of real devices.

\textbf{Application model.} The workload consists of QTasks of four kinds. Abstract QTasks follow the datasets of iQuantum: we used 2, 5 and 10 qubits, 5, 20 and 60 layers and 1\,000 shots, which gives nine QTasks per device and 63 in all. Circuit QTasks carry OpenQASM programs: a five-qubit Greenberger-Horne-Zeilinger (GHZ) circuit with 2\,000 shots, the CHSH circuits of a Bell test and a distance-3 repetition-code memory. A batch of 32 QTasks is placed by the lottery broker across all devices. Finally, a variational loop~\cite{cerezo2021variational} alternates classical optimisation steps with an ansatz circuit on a QPU, as hybrid algorithms do.

\textbf{Simulation environment.} The quantum datacenter holds one twin QNode for each of the seven devices of QPUTwin (Table~\ref{tab:twins}): two trapped-ion devices with all-to-all connectivity and five superconducting devices with sparse coupling maps, between 36 and 156 qubits. Every twin uses the noise model of its published calibration. For the placement studies, we also used the calibrated IBM QNodes and the cloud-edge infrastructure that ship with iQuantum, described in Section~\ref{sec:rq1}.

\begin{table}[t]
\caption{Case study 1: the twin QNodes of the multi-architecture quantum cloud~\cite{mondal2026qputwin}.}
\label{tab:twins}
\centering
\footnotesize
\rowcolors{2}{QPUTwinStripe}{white}
\begin{tabular}{@{}l l l r@{}}
\toprule
\rowcolor{QPUTwinHeader}
\textbf{Device} & \textbf{Vendor} & \textbf{Architecture} & \textbf{Qubits} \\
\midrule
Helios & Quantinuum & trapped ion, all-to-all & 98 \\
Forte & IonQ & trapped ion, all-to-all & 36 \\
Ankaa-3 & Rigetti & superconducting & 84 \\
Emerald & IQM & superconducting & 54 \\
Heron~r3 & IBM & superconducting & 156 \\
Nighthawk & IBM & superconducting & 120 \\
Willow & Google & superconducting & 105 \\
\bottomrule
\end{tabular}
\end{table}

\textbf{Validity of the twins.} The case study is only as good as its twins, so we checked them at two levels before using them. At the level of the model, QPUTwin's comparison suite (shipped with its repository) runs the twins' compiled circuits under an independently written Qiskit Aer noise model built from the same calibration: over 231 circuits on all seven twins, the two agree to a median of 0.0007 in fidelity when idle decoherence is left out of both. For the three twins built from vendor calibration snapshots, IBM's and Google's own noise models for those snapshots agree with the twins to a median of at most 0.0014. The twins therefore implement their calibrated noise models correctly.

At the level of the hardware, we compared the twins with two independent studies that measured GHZ states on four of the seven devices without error mitigation (Table~\ref{tab:twinhw}). Hern\'andez et al.~\cite{hernandez2026ghz} measured \texttt{ibm\_miami} (Nighthawk~r1, the device whose calibration snapshot the Nighthawk twin uses), \texttt{ibm\_pittsburgh} (Heron~r3; the Heron twin uses the snapshot of its sister device \texttt{ibm\_boston}) and IQM Emerald in July 2026, with a linear H+CNOT ladder that starts in the centre and a direct fidelity estimate $Y$. Oralkhan and Zhaxalykov~\cite{oralkhan2026hardware} measured Rigetti Ankaa-3 in September 2025 with a CNOT fan-out and the bound $F \ge (P_0 + P_1)/2 + \langle X^{\otimes n}\rangle/2$ from 100 shots per setting. We ran the same circuits on the twins with 10\,000 shots in each of the $Z$ and $X$ bases and computed the same quantities: the population $P = P_0 + P_1$ and $F_X = (P + \langle X^{\otimes n}\rangle)/2$, which equals the GHZ fidelity for a state with real coherence. The noisy runs grow steeply with width: both bases took 17 to 25\,s at 16 qubits, 161 to 206\,s at 19 qubits and 518\,s on Emerald at 20 qubits, so we stopped there.

\begin{table}[t]
\caption{Case study 1: QPUTwin twins against GHZ states measured on the real processors~\cite{hernandez2026ghz,oralkhan2026hardware}. Twin: $F_X$ with a 95\,\% shot-noise interval and the population $P$, 10\,000 shots per basis. Hardware: $Y$ (direct fidelity estimation, 2\,952 stabiliser samples; $P$ only reported at the largest passing size) for the first three devices, and the fidelity bound $F$ with its 95\,\% bootstrap interval (100 shots) for Ankaa-3.}
\label{tab:twinhw}
\centering
\footnotesize
\setlength{\tabcolsep}{3.5pt}
\rowcolors{3}{QPUTwinStripe}{white}
\begin{tabular}{@{}l l r l r l r r@{}}
\toprule
\rowcolor{QPUTwinHeader}
\textbf{Twin (calibration)} & \textbf{Hardware measured} & $n$ & \textbf{Twin $F_X$} & \textbf{Twin $P$} & \textbf{Hardware} & \textbf{Hw.\ $P$} & $\Delta$ \\
\midrule
Nighthawk (\texttt{ibm\_miami} snapshot) & \texttt{ibm\_miami}, Jul 2026 & 16 & 0.678 [0.669, 0.687] & 0.759 & $Y = 0.472$ & -- & $+0.21$ \\
 & & 17 & 0.657 [0.648, 0.666] & 0.731 & $Y = 0.517$ & -- & $+0.14$ \\
 & & 18 & 0.636 [0.627, 0.645] & 0.721 & $Y = 0.423$ & 0.63 & $+0.21$ \\
 & & 19 & 0.620 [0.611, 0.630] & 0.709 & $Y = 0.379$ & -- & $+0.24$ \\
Heron~r3 (\texttt{ibm\_boston} snapshot) & \texttt{ibm\_pittsburgh}, Jul 2026 & 16 & 0.876 [0.870, 0.882] & 0.904 & $Y = 0.560$ & -- & $+0.32$ \\
 & & 19 & 0.842 [0.836, 0.849] & 0.884 & $Y = 0.575$ & -- & $+0.27$ \\
Emerald (nominal medians) & IQM Emerald, Jul 2026 & 16 & 0.379 [0.369, 0.390] & 0.463 & $Y = 0.560$ & -- & $-0.18$ \\
 & & 19 & 0.307 [0.297, 0.318] & 0.377 & $Y = 0.424$ & -- & $-0.12$ \\
 & & 20 & 0.287 [0.276, 0.297] & 0.359 & $Y = 0.421$ & 0.54 & $-0.13$ \\
Ankaa-3 (nominal medians) & Ankaa-3, Sep 2025 & 6 & 0.677 [0.668, 0.686] & 0.749 & $F = 0.070$ [$-0.030$, 0.170] & -- & $+0.61$ \\
 & & 10 & 0.401 [0.391, 0.412] & 0.496 & $F = 0.085$ [$-0.015$, 0.180] & -- & $+0.32$ \\
\bottomrule
\end{tabular}
\end{table}

The comparison draws a clear line around what the twins can claim. They do not predict the absolute fidelity of a GHZ state on hardware: the difference ranges from $-0.18$ to $+0.61$, far beyond the shot noise of either side. With two devices for each kind of calibration, its sign follows the source of the calibration, a pattern that more devices would have to confirm. The two twins built from IBM's per-qubit snapshots are optimistic by 0.14 to 0.32, even though the Nighthawk snapshot is close to the medians that the study recorded on the same device at run time (CZ error 0.29 against 0.32\,\%, readout error 1.8 against 2.0\,\%, $T_1$ 330 against 304\,$\mu$s); the populations are optimistic as well (0.72 against 0.63 at 18 qubits), so the gap is not an artefact of the fidelity estimator. Effects that calibration medians do not describe, such as variation along the chosen chain of qubits, crosstalk, leakage and drift between calibration and run, are the likely causes. The twin built from Emerald's nominal medians, whose readout error of 3\,\% is more than twice the 1.24\,\% measured, is pessimistic by 0.12 to 0.18, and the twin built from Ankaa-3's nominal medians is far too optimistic for a device whose measured GHZ states had almost no fidelity left at six qubits. The twins preserve the order of the two IBM devices, Heron~r3 ahead of Nighthawk at 16 and 19 qubits, but not the order across vendors. On hardware, Emerald equals Heron~r3 at 16 qubits and beats Nighthawk at 16 and 19 qubits, while the twins rank it last, so a scheduler that chose a device by twin fidelity would have preferred Nighthawk to Emerald, the opposite of what the hardware measured. We therefore read the fidelities and hardware times of the twins in this case study as predictions of each device's calibrated model, which is what a scheduler can know before it runs a job, and not as forecasts of a run on hardware. No study we know of publishes the hardware time of individual jobs, so the timing of the twins remains validated only against their models.

\textbf{Compared models and policies.} We compared two models of QPU execution and two placement policies.
\begin{itemize}
\item \emph{Attribute model.} The model of iQuantum: the hardware time of a QTask is given by Equation~\eqref{eq:clops}, and the QTask has no counts and no fidelity. To give this model its best chance, we fed it the CLOPS that \iq{} estimates from each twin's calibration, so that both models describe the same device.
\item \emph{Twin model.} The model of \iq{}: the twin executes the QTask by Algorithm~\ref{alg:twin} and returns counts and a hardware time.
\item \emph{Legacy lottery.} The placement rules of iQuantum, kept in \iq{} as a legacy mode.
\item \emph{Corrected lottery.} The placement rules of Equation~\eqref{eq:tickets}.
\end{itemize}

\begin{figure}[t]
\centering
\includegraphics[width=\textwidth]{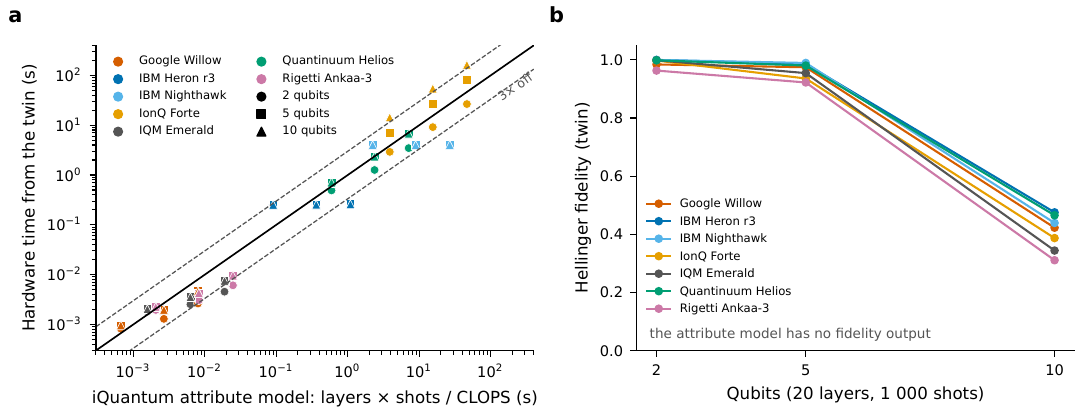}
\caption{Case study 1: the attribute model of iQuantum~\cite{nguyen2024iquantum} against QPUTwin twins~\cite{mondal2026qputwin} for 63 QTasks. (a) Hardware time returned by the twin against the time of the attribute model, with the factor-of-three band; (b) Hellinger fidelity of the counts at 20 layers, which the attribute model cannot provide.}
\label{fig:attribute}
\end{figure}

\textbf{Results.} Figures~\ref{fig:attribute} and~\ref{fig:twins} summarise the results, which we discuss metric by metric.

\begin{itemize}
\item \emph{Hardware time.} Figure~\ref{fig:attribute}a compares, for each of the 63 abstract QTasks, the time of the attribute model with the time that the twin returns after executing the circuit. The attribute model departs from the twins' estimates by up to 6.7 times too long and 3.7 times too short, with a median factor of 1.80 (95\,\% bootstrap interval over the 63 QTasks: 1.73 to 2.22). Both are models, so this is the error of the attribute model relative to each device's calibration and not relative to a measured run. The departures are systematic, and their causes can be read from the devices. The model ignores circuit width, so it gives a 2-qubit and a 10-qubit QTask the same time, while the time on the IonQ Forte twin grows from 2.9 to 14.4\,s with the width at five layers. On a trapped-ion device, a wider circuit has more two-qubit gates, and each of them is slow. The model also misses fixed costs per job: IBM Nighthawk takes about 4.0\,s for every QTask, where the model predicts 2.2 to 26.7\,s, because the time of a short job on this device is set by its control system and not by its circuit. The 63 twin runs took 23\,s of wall time, including the start of the seven bundled twins.

\item \emph{Fidelity.} The attribute model has no fidelity at all, while the twins report Hellinger fidelities from 0.9999 down to 0.26, and every 10-qubit QTask falls below 0.57 (Figure~\ref{fig:attribute}b). A wide circuit on a superconducting device needs swap gates to follow the coupling map, and every added two-qubit gate adds error. A scheduling policy that sees only attributes would send such a QTask to the device with the highest CLOPS and receive counts that are mostly noise, and the simulation would not show it.

\begin{figure}[t]
\centering
\includegraphics[width=\textwidth]{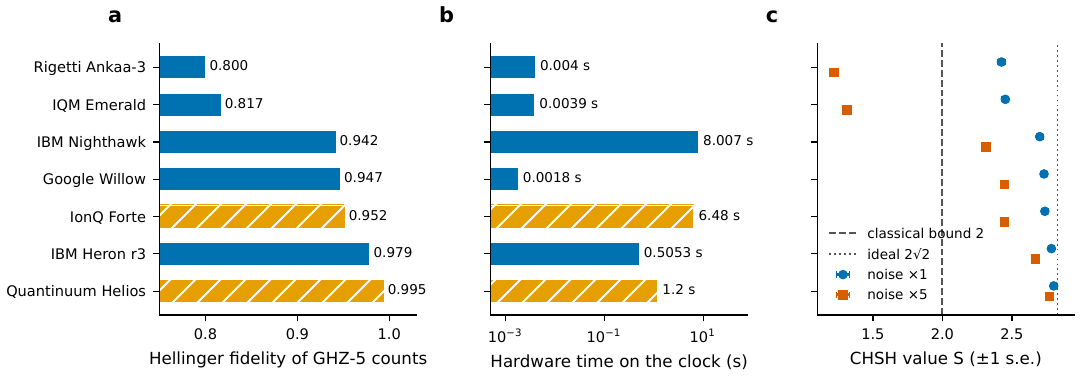}
\caption{Case study 1: twins in the loop~\cite{mondal2026qputwin}. (a) Hellinger fidelity of GHZ-5 counts on each twin; (b) hardware time that each twin adds to the clock; (c) CHSH value at calibrated and five-fold noise. Trapped-ion twins are hatched.}
\label{fig:twins}
\end{figure}

\item \emph{Choice of backend.} Figure~\ref{fig:twins} runs the same five-qubit GHZ circuit with 2\,000 shots on all seven twins. Each twin compiled it to a depth of 9 or 10 with four two-qubit gates, so the circuits are comparable. The Hellinger fidelity follows the calibrated two-qubit error: Quantinuum Helios reaches 0.995 and Rigetti Ankaa-3 0.800. The hardware time spans more than three orders of magnitude, from 1.8\,ms on Google Willow to 8.0\,s on IBM Nighthawk, so the twin that a broker chooses changes the clock as much as the fidelity. The architectures thus trade speed against quality, and no single attribute ranks them. A CHSH test on every twin shows the same ordering. All seven twins violate the classical bound at calibrated noise, but at five times the noise IQM Emerald and Rigetti Ankaa-3 no longer do ($S = 1.313$ and 1.219), while Quantinuum Helios keeps $S = 2.771$. A distance-3 repetition-code memory, at twenty times the calibrated noise, lowers the error from 0.1266 to 0.0450 on IonQ Forte and from 0.0125 to 0.0004 on Quantinuum Helios, so a user can also ask how much a code helps on a given device.

\item \emph{Placement and makespan.} When the lottery broker placed 32 QTasks across the seven twins, all of them succeeded, and the Quantinuum Helios twin set the makespan of 223.9\,s with its trapped-ion timing. In the variational loop on the IBM Heron twin, each ansatz adds 0.505\,s of hardware time to the clock, so the share of quantum time in a hybrid algorithm can be measured directly. The corrected lottery changes placements wherever QNodes tie in an attribute, which is common in a heterogeneous fleet. In \texttt{iQuantumExample7}, where two of five devices share a quantum volume of 64 and 2\,400 CLOPS, it shortens the mean makespan by 8\,\% (486\,742 against 528\,606\,s; Table~\ref{tab:rq1}). In the cloud-edge infrastructure of Section~\ref{sec:rq1}, it shortens the completion time of Sets~1 and~2 by 28\,\% and 21\,\%, because QNodes that the original rules starved now receive work.
\end{itemize}

\subsection{Case study 2: networked and secured quantum computing}\label{sec:cs2}

Distributed quantum computing joins QPUs that are too small on their own by teleporting gates between them, and every teleported gate consumes one entangled pair. The data that hybrid workflows move between classical and quantum datacenters must also be protected, and QKD is the method whose security does not rest on computational assumptions. Both uses depend on a network that delivers entanglement or key at a finite rate, and the workload waits whenever the network falls behind. We modelled such an environment in \iq{} to study how repeaters, routing and attacks change what the workload experiences.

\textbf{Application model.} The workload has four parts. Entanglement requests ask for pairs between two end nodes 100, 200 and 400\,km apart, and between users of a shared metropolitan network. A distributed circuit is cut into two halves that run on two QPUs and need 12 Bell pairs for their teleported CNOT gates. A QKD-secured workflow of twelve jobs moves the data of each job to a QPU over a 25\,km decoy-state BB84 link, encrypts each transfer with a one-time pad and authenticates it. Finally, BB84 and E91 runs under attack test whether the keys that the protocol accepts are secure.

\textbf{Simulation environment.} The fibre attenuates by 0.2\,dB/km, the sources emit at 1\,MHz with a fidelity of 0.98, the detectors have an efficiency of 90\,\% and stored pairs are discarded after a cutoff of 50\,ms. The repeater chains place repeaters at equal spacing between the end nodes. The QKD links run blocks of pulses on the clock by Algorithm~\ref{alg:qkd}, with an eavesdropper that can intercept and resend a fraction of the photons or split multi-photon pulses, and that is active for a configured window of the run.

\textbf{Compared configurations.} We compared direct links with repeater chains, routing by hop count with routing by expected generation time, single-photon sources with weak coherent sources without and with decoy states, and honest links with attacked ones.

\textbf{Results.} We discuss each part of the workload in turn.

\begin{table}[t]
\caption{Case study 2: entanglement distribution with and without repeaters (0.2\,dB/km, 1\,MHz sources, 90\,\% detectors, source fidelity 0.98, 50\,ms cutoff, 20 pairs per request). Means over 30 network seeds, with 95\,\% confidence intervals in brackets.}
\label{tab:repeaters}
\centering
\footnotesize
\rowcolors{2}{QPUTwinStripe}{white}
\begin{tabular}{@{}r r l l r@{}}
\toprule
\rowcolor{QPUTwinHeader}
\textbf{Distance (km)} & \textbf{Repeaters} & \textbf{Pairs/s} & \textbf{Fidelity} & \textbf{Swaps} \\
\midrule
100 & 0 & 15.07 [14.04, 16.09] & 0.9800 & 0 \\
100 & 3 & 705.8 [682.4, 729.1] & 0.9199 [0.9198, 0.9200] & 60 \\
200 & 0 & 0.0753 [0.0702, 0.0805] & 0.9800 & 0 \\
200 & 7 & 431.3 [422.5, 440.2] & 0.8466 [0.8465, 0.8468] & 140 \\
400 & 0 & $3.77\times10^{-6}$ [3.51, 4.02]$\times10^{-6}$ & 0.9800 & 0 \\
400 & 7 & 98.85 [95.88, 101.8] & 0.8265 [0.8257, 0.8273] & 140 \\
\bottomrule
\end{tabular}
\end{table}

\begin{itemize}
\item \emph{Entanglement rate and fidelity.} Table~\ref{tab:repeaters} shows the effect of repeaters. Over 100\,km, three repeaters raise the rate from 15 to 706 pairs per second, at a fidelity of 0.920 instead of 0.980. Over 400\,km, seven repeaters turn $3.8\times10^{-6}$ pairs per second into 98.9. The intervals over 30 seeds are narrow, so these differences of one to seven orders of magnitude are not effects of the random link attempts. The loss of a fibre grows exponentially with its length, so a direct link pays the full loss at once, while a chain pays it on short hops that succeed often and joins them by swaps. Each swap multiplies the Werner parameters of Equation~\eqref{eq:swap}, which is why the fidelity falls as repeaters are added.

\item \emph{Routing.} On a shared metropolitan network, routing by hop count gives Alice and Dave their direct link at 6.89 pairs per second, while routing by expected generation time sends them through two repeaters at 606 pairs per second and a fidelity of 0.911. The shortest route is thus not the fastest one, and the choice of metric is a policy that \iq{} lets a researcher compare. Teleportation with the delivered pairs reaches the analytic fidelity $(2F+1)/3$ on every route we tested.

\item \emph{Distributed computing.} For the distributed circuit, the network delivered the 12 Bell pairs 0.045\,s after the request (mean over 50 seeds; 95\,\% interval 0.042 to 0.047\,s), with a mean fidelity of 0.957. Yet the 12 teleported CNOTs carry a fidelity factor of only 0.588 [0.587, 0.590], the product of the 12 pair fidelities, because the infidelity of each pair enters every gate that consumes it. Pairs of fidelity 0.957 thus cap this circuit near 0.59 before any gate error of the two QPUs is counted, and the shared clock places their delivery at 0.045\,s in the same run as the QPU work that waits for it.

\begin{figure}[t]
\centering
\includegraphics[width=\textwidth]{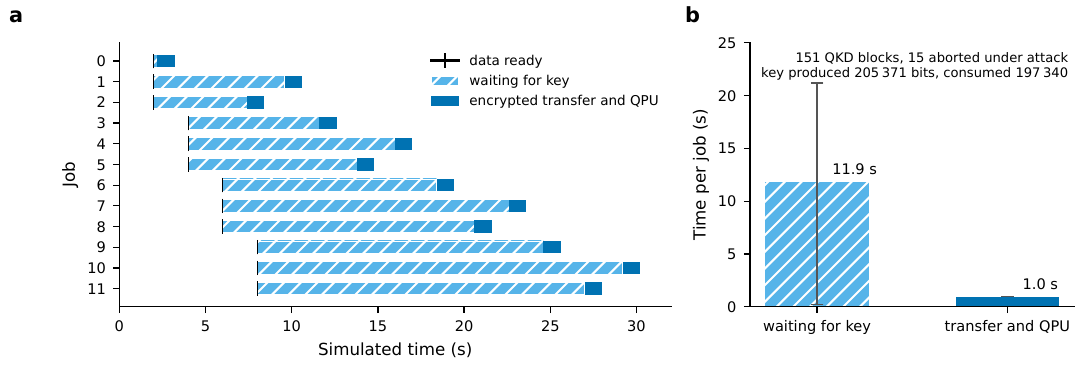}
\caption{Case study 2: QKD-secured workflow, one run of the shipped example. (a) Each job waits for key after its data is ready, then runs its encrypted transfer and QPU step; (b) mean time per job, with the range of the waiting time.}
\label{fig:workflow}
\end{figure}

\item \emph{Key supply as a workload metric.} In the QKD-secured workflow, each transfer is encrypted with a one-time pad and authenticated, at 16\,445 key bits. The eavesdropper was active for part of the run. In the run of the shipped example (Figure~\ref{fig:workflow}), 15 of 151 key blocks aborted while Eve was on the line, and all jobs completed securely by 30.2\,s, but they waited 0.2 to 21.2\,s for key (11.9\,s on average), while each QPU step took 1\,s. Over 30 seeds of the QKD link, all jobs completed securely in every seed; the mean wait was 11.45\,s [11.37, 11.52], the longest wait 20.18\,s [20.05, 20.31] and the makespan 29.18\,s [29.05, 29.31], with 15.2 aborted blocks per run on average. The key rate set the makespan, and a faster QPU would not have shortened it. This result needs the QKD link and the workload on one clock: the link alone reports a key rate, and the workload alone has no reason to wait.

\begin{table}[t]
\caption{Case study 2: BB84 over 25\,km ($6\times10^5$ pulses) under attack, with the ground-truth audit. Means over 30 seeds with 95\,\% confidence intervals; the audit column counts the seeds with each verdict. Y1: estimated single-photon fraction; Eve knows: fraction of the raw key known to the eavesdropper.}
\label{tab:audit}
\centering
\footnotesize
\setlength{\tabcolsep}{3.5pt}
\rowcolors{2}{QPUTwinStripe}{white}
\begin{tabular}{@{}l l l l l l@{}}
\toprule
\rowcolor{QPUTwinHeader}
\textbf{Scenario} & \textbf{QBER} & \textbf{Y1} & \textbf{Final key} & \textbf{Eve knows} & \textbf{Audit} \\
\midrule
Single photon, no attack & 0.0098 [0.0095, 0.0102] & 1 & 63\,644 [63\,412, 63\,877] & 0 & 30 SECURE \\
Single photon, intercept-resend 25\,\% & 0.0712 [0.0701, 0.0723] & 1 & 14\,298 [13\,909, 14\,688] & 12.51\,\% [12.46, 12.55] & 30 SECURE \\
Single photon, intercept-resend 50\,\% & 0.1329 [0.1316, 0.1342] & -- & 0 & -- & 30 aborted \\
Weak coherent, no decoy, no attack & 0.0099 [0.0094, 0.0104] & 1 & 29\,592 [29\,447, 29\,738] & 0 & 30 SECURE \\
\rowcolor{QPUTwinHighlight}
Weak coherent, no decoy, PNS & 0.0102 [0.0095, 0.0108] & 1 & 29\,429 [29\,232, 29\,626] & 62.14\,\% [62.04, 62.24] & \textbf{30 LEAKED} \\
Weak coherent with decoys, no attack & 0.0099 [0.0093, 0.0104] & 0.519 [0.513, 0.525] & 9\,554 [9\,294, 9\,815] & 0 & 30 SECURE \\
Weak coherent with decoys, PNS & 0.0104 [0.0096, 0.0111] & 0.257 [0.252, 0.261] & 2\,797 [2\,605, 2\,988] & 62.23\,\% [62.12, 62.34] & 30 SECURE \\
\bottomrule
\end{tabular}
\end{table}

\item \emph{Ground-truth security.} Table~\ref{tab:audit} runs BB84 over 25\,km with $6\times10^5$ pulses under several attacks, each with 30 seeds. With a single-photon source, intercept-resend raised the QBER in proportion to the attack, the run aborted above 11\,\%, and every surviving key was SECURE. Without decoy states, the PNS attack left the QBER at 1.02\,\% [0.95, 1.08], indistinguishable from the 0.99\,\% without an attack, because Eve keeps a photon of each multi-photon pulse and disturbs nothing that Bob measures. The analysis therefore accepted keys of 29\,429 bits on average. The audit showed that Eve knew 62.1\,\% of the raw key behind them and flagged the key as LEAKED in all 30 seeds. With decoy states, the same attack lowered the estimated single-photon fraction from 0.519 to 0.257, the analysis shortened the key to 2\,797 bits on average, and the audit found no leak in any of the 30 seeds. No physical experiment can produce the last column of this table, because only the emulator knows $n_E$.

\begin{table}[t]
\caption{Case study 2: E91 with a CHSH test, 400\,000 pairs per run. $S$ with one standard error; the QBER is estimated from a random 10\,\% of the key bits, which are about 2/9 of the coincidences. DI fraction: device-independent key fraction.}
\label{tab:e91}
\centering
\footnotesize
\rowcolors{2}{QPUTwinStripe}{white}
\begin{tabular}{@{}l r r r r r l@{}}
\toprule
\rowcolor{QPUTwinHeader}
\textbf{Scenario} & \textbf{Coincidences} & \textbf{$S$} & \textbf{QBER} & \textbf{DI fraction} & \textbf{Final key} & \textbf{Decision} \\
\midrule
10\,km, honest source & 204\,722 & $2.729 \pm 0.010$ & 0.0191 & 0.778 & 24\,415 & accepted \\
40\,km, honest source & 51\,244 & $2.755 \pm 0.019$ & 0.0140 & 0.824 & 6\,435 & accepted \\
80\,km, honest source & 8\,226 & $2.777 \pm 0.047$ & 0.0000 & 0.867 & 803 & accepted \\
20\,km, Eve on 30\,\% of pairs & 129\,275 & $2.299 \pm 0.014$ & 0.0980 & 0.246 & 0 & aborted (no key left) \\
20\,km, Eve on all pairs & 129\,175 & $1.358 \pm 0.016$ & 0.2668 & 0.000 & 0 & aborted (no violation) \\
\bottomrule
\end{tabular}
\end{table}

\item \emph{Device-independent keys.} The CHSH test certifies E91 keys (Table~\ref{tab:e91}). An honest source violates the bound at 10 to 80\,km with $S$ between 2.729 and 2.777. An eavesdropper on 30\,\% of the pairs lowers $S$ to 2.299: the pairs still violate the bound, but the device-independent fraction falls to 0.246 and no secret key survives error correction. An eavesdropper on all pairs removes the violation, and the run aborts. At 80\,km only about 180 key bits were sampled, and with the 1.4\,\% QBER of the 40\,km link such a sample has no error with a probability of 0.08, so the QBER of 0 reflects the small sample; $S$ also lies within one standard error of its 10 and 40\,km values.
\end{itemize}

\subsection{Case study 3: fault-tolerant quantum computing}\label{sec:cs3}

QPUs are taken offline for recalibration and repair, and the work that an interruption destroys is expensive, because QPU time is scarce and billed. Fault-tolerant processors add a second dimension: a logical workload needs a code distance, and the distance sets how many physical qubits it needs, so a workload that fits on one device may not fit on another. A provider must decide how to recover interrupted QTasks and where logical workloads can run at all. We modelled both questions in \iq{}.

\textbf{Application model.} The physical workload consists of 40 QTasks of about 900\,s each. The logical workload consists of error-corrected QTasks at a physical error of $10^{-3}$, among them a 20-qubit quantum Fourier transform and a 60-qubit chemistry kernel. A full-stack scenario then joins this case study with the previous two.

\textbf{Simulation environment.} The 40 QTasks run on four QPUs whose failures follow exponential distributions with an MTBF of 7\,200\,s and an MTTR of 600\,s. Every policy was run with the same 50 failure seeds, and Table~\ref{tab:ft} reports the mean over the seeds with a 95\,\% confidence interval. The logical QTasks are offered QNodes of different sizes, among them a 100\,000-qubit device.

\textbf{Compared policies.} We compared three recovery policies of Algorithm~\ref{alg:recovery}.
\begin{itemize}
\item \emph{None.} An interrupted QTask fails.
\item \emph{Retry.} An interrupted QTask is retried up to five times on another QNode, with all of its shots.
\item \emph{Retry with checkpoints.} As before, but the shots that finished before the failure are kept, and only the remaining shots are retried.
\end{itemize}

\textbf{Results.} Table~\ref{tab:ft} compares the three policies.

\begin{table}[t]
\caption{Case study 3: recovery policies for 40 QTasks on four failing QPUs. Means over 50 seeds, with 95\,\% Student-$t$ confidence intervals in brackets; the success rate of all $40 \times 50$ QTasks has a 95\,\% Wilson interval. Attempts: dispatches to a QNode, summed over the 40 QTasks, including moves of queued QTasks that a failure returned before they started; failures: QNode failures during the run, which lasts longer under some policies.}
\label{tab:ft}
\centering
\footnotesize
\rowcolors{2}{QPUTwinStripe}{white}
\setlength{\tabcolsep}{4pt}
\begin{tabular}{@{}l l l l l l@{}}
\toprule
\rowcolor{QPUTwinHeader}
\textbf{Policy} & \textbf{Succeeded} & \textbf{Makespan (s)} & \textbf{Wasted QPU (s)} & \textbf{Attempts} & \textbf{Failures} \\
\midrule
None & 88.4\,\% [86.9, 89.7] & 13\,114 [12\,652, 13\,577] & 2\,291 [2\,006, 2\,576] & 64.0 [59.9, 68.2] & 6.1 [5.4, 6.8] \\
Retry up to 5 times & 100\,\% [99.8, 100] & 15\,238 [14\,650, 15\,826] & 2\,604 [2\,252, 2\,955] & 73.1 [67.4, 78.8] & 7.0 [6.1, 7.8] \\
\rowcolor{QPUTwinHighlight}
Retry with checkpoints & 100\,\% [99.8, 100] & 14\,165 [13\,651, 14\,678] & 0.72 [0.61, 0.82] & 71.3 [66.2, 76.5] & 6.5 [5.7, 7.3] \\
\bottomrule
\end{tabular}
\end{table}

\begin{itemize}
\item \emph{Success and makespan.} Without recovery, only 88.4\,\% of the QTasks succeeded (95\,\% interval 86.9 to 89.7\,\%; Table~\ref{tab:ft}). Retrying up to five times saved all of them but lengthened the mean makespan by 16\,\%, because every retry restarts its QTask from the first shot and joins the queue of another QPU. Checkpoints kept the success rate at 100\,\% and shortened the mean makespan to 14\,165\,s, 7\,\% less than retries alone, since a retried QTask now runs only the shots that were lost. Because every policy ran on the same failure seeds, we also compared them seed by seed: checkpoints shorten the makespan by 1\,073\,s (95\,\% interval 863 to 1\,283\,s; paired $t$-test, $p < 10^{-13}$).

\item \emph{Wasted QPU time.} Retries alone wasted 2\,604\,s of QPU time on average, 313\,s more than the 2\,291\,s lost without recovery (paired 95\,\% interval 155 to 470\,s, $p = 2\times10^{-4}$), because retried QTasks can be interrupted again. Checkpoints reduced the waste to 0.72\,s: with shot-level checkpoints, a failure loses at most the shot that was running. On a billed QPU, this difference is a direct cost.

\item \emph{Placement of logical workloads.} For the logical QTasks at a physical error of $10^{-3}$, the planner chose distances of 11, 13 and 15. The 20-qubit quantum Fourier transform needs 21\,970 physical qubits and was placed on the 100\,000-qubit device, while the 60-qubit chemistry kernel needs 138\,600 and was reported as unplaceable. The broker makes this decision before dispatch, so a logical workload never occupies a queue that it cannot use.

\begin{table}[t]
\caption{Case study 3: logical error rates of the code-level engine under depolarising noise. An asterisk marks a rate below that of an unprotected qubit; \dag{} marks no logical failure in the sampled shots.}
\label{tab:codes}
\centering
\footnotesize
\rowcolors{2}{QPUTwinStripe}{white}
\begin{tabular}{@{}l r r l r r r@{}}
\toprule
\rowcolor{QPUTwinHeader}
\textbf{Code} & \textbf{Data} & \textbf{Physical} & \textbf{Decoder} & $p = 0.005$ & $p = 0.01$ & $p = 0.05$ \\
\midrule
Repetition, $d = 3$ & 3 & 5 & union-find & $9.20\times10^{-3}$ & $2.11\times10^{-2}$ & $9.57\times10^{-2}$ \\
Steane & 7 & 13 & lookup & $7.50\times10^{-4}$* & $1.50\times10^{-3}$* & $3.78\times10^{-2}$* \\
Shor & 9 & 17 & union-find & $3.50\times10^{-4}$* & $1.50\times10^{-3}$* & $3.36\times10^{-2}$* \\
Surface, $d = 3$ & 9 & 17 & union-find & $5.50\times10^{-4}$* & $1.70\times10^{-3}$* & $3.82\times10^{-2}$* \\
Surface, $d = 7$ & 49 & 97 & union-find & 0\textsuperscript{\dag} & $1.00\times10^{-4}$* & $1.19\times10^{-2}$* \\
\bottomrule
\end{tabular}
\end{table}

\item \emph{Codes.} At the code level, the engine behaves as theory predicts (Table~\ref{tab:codes}). Every code except the repetition code beats an unprotected qubit from $p = 0.005$ to 0.05; the repetition code corrects only bit flips, so the phase errors of depolarising noise leave it worse than a bare qubit. Larger surface codes do better, and the sampled repetition code matches the exact binomial formula within its standard error. The accuracy and speed of the decoder are compared with Stim and PyMatching~2 in Section~\ref{sec:sota}.

\item \emph{Full stack.} The full-stack scenario combines all three case studies: 8 cloudlets, 14 QTasks with two QNode outages and two retries, 10 entangled pairs, a QKD link that produced 39\,244 key bits and seven experiments. It simulates 95.9\,s in 1.95\,s of wall time and produces a ten-page report, two pages of which are shown in Figure~\ref{fig:report-pages}.
\end{itemize}

\subsection{Validation as the successor of iQuantum}\label{sec:rq1}

Users of iQuantum must be able to move to \iq{} without losing their results, so we ran every example that the two toolkits share in both, with \iq{} in legacy lottery mode, and then compared them on a large cloud-edge workload. The 83 examples of CloudSim~7 run in \iq{} as well, so users of either toolkit can move to it.

\begin{figure}[t]
\centering
\includegraphics[width=\textwidth]{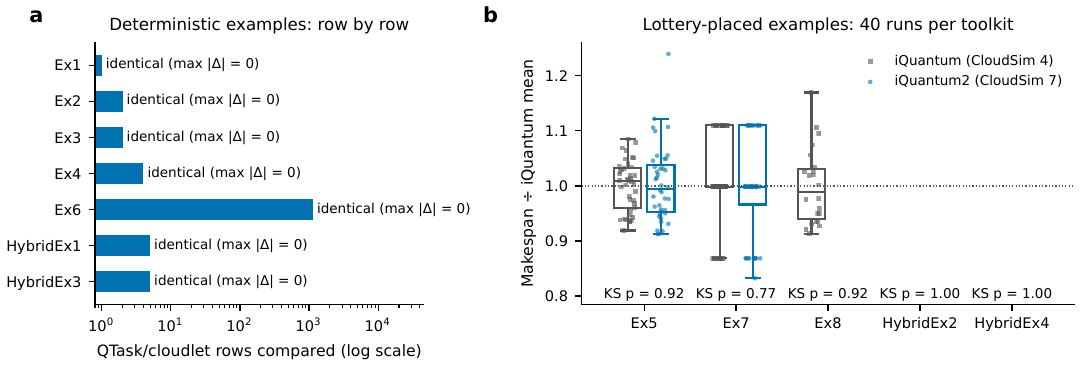}
\caption{\iq{} against iQuantum~\cite{nguyen2024iquantum}. (a) Deterministic examples, compared row by row; (b) makespans of the lottery-placed examples over 40 runs per toolkit, divided by the mean of iQuantum, with the Kolmogorov-Smirnov $p$-values.}
\label{fig:successor}
\end{figure}

\textbf{Shipped examples.} Seven examples are deterministic. Their 1\,152 output rows are identical to those of iQuantum~\cite{nguyen2024iquantum}, and the largest absolute difference is zero (Figure~\ref{fig:successor}a). Five examples place QTasks with the unseeded lottery, so we ran each 40 times per toolkit (Table~\ref{tab:rq1}). The Kolmogorov-Smirnov test finds no difference in makespan ($p \ge 0.766$), and the $\chi^2$ test finds none in the allocation of QTasks to QNodes ($p \ge 0.213$).

\begin{table}[t]
\caption{Lottery-placed examples, 40 runs per toolkit. Left: \iq{} in legacy mode against iQuantum~\cite{nguyen2024iquantum}. Right: \iq{} with the corrected lottery.}
\label{tab:rq1}
\centering
\footnotesize
\setlength{\tabcolsep}{4pt}
\rowcolors{3}{QPUTwinStripe}{white}
\begin{tabular}{@{}l r r r r r r@{}}
\toprule
\rowcolor{QPUTwinHeader}
 & \multicolumn{4}{c}{\textbf{Legacy mode}} & \multicolumn{2}{c}{\textbf{Corrected lottery}} \\
\rowcolor{QPUTwinHeader}
\textbf{Example} & \makecell{Makespan,\\iQuantum (s)} & \makecell{Makespan,\\\iq{} (s)} & KS $p$ & $\chi^2$ $p$ & \makecell{Makespan,\\\iq{} (s)} & KS $p$ \\
\midrule
\texttt{iQuantumExample5} & 105\,962.1 & 106\,354.4 & 0.919 & 0.378 & 104\,261.2 & 0.266 \\
\texttt{iQuantumExample7} & 526\,636.7 & 524\,445.0 & 0.766 & 0.213 & 486\,742.0 & $<0.001$ \\
\texttt{iQuantumExample8} & 106\,279.9 & 105\,911.4 & 0.919 & 0.928 & 104\,826.2 & 0.990 \\
\texttt{iQuantumHybridExample2} & 19\,186.7 & 19\,030.6 & 1.000 & 0.823 & 19\,049.6 & 0.405 \\
\texttt{iQuantumHybridExample4} & 685\,263.6 & 685\,263.6 & 1.000 & 0.922 & 685\,263.6 & 1.000 \\
\bottomrule
\end{tabular}
\end{table}

\textbf{Cloud-edge workloads (E1b).} We next compared the two toolkits on the cloud-edge infrastructure that ships with iQuantum~\cite{nguyen2024iquantum}: five 27-qubit edge QNodes and six 127-qubit cloud QNodes, with lottery selection and space-shared QNodes. Four MQT Bench workload sets of 298, 1\,133, 5\,818 and 7\,315 QTasks passed through it, five times per set in each toolkit (Table~\ref{tab:paper}). Completion time and cumulative QPU time agree within the spread of the unseeded lottery. \iq{} is slightly slower on the two small sets, where the start-up of its larger engine dominates (0.43 against 0.37\,s and 0.58 against 0.55\,s), and 7 to 9\,\% faster on the two large ones. Peak memory is similar, at 146 to 588\,MB against 141 to 604\,MB.

\begin{table}[t]
\caption{\iq{} against iQuantum~\cite{nguyen2024iquantum} on the cloud-edge workloads. All values are medians of five runs; completion (Compl.) and cumulative QPU time are simulated hours.}
\label{tab:paper}
\centering
\footnotesize
\setlength{\tabcolsep}{3.4pt}
\rowcolors{3}{QPUTwinStripe}{white}
\begin{tabular}{@{}l r r r r r r r r@{}}
\toprule
\rowcolor{QPUTwinHeader}
\textbf{Workload} & \multicolumn{4}{c}{\textbf{iQuantum}} & \multicolumn{4}{c}{\textbf{\iq{} (legacy mode)}} \\
\rowcolor{QPUTwinHeader}
 & Wall (s) & MB & Compl. & QPU & Wall (s) & MB & Compl. & QPU \\
\midrule
Set 1, 298 QTasks & 0.37 & 141 & 25.1 & 62.5 & 0.43 & 146 & 25.0 & 62.8 \\
Set 2, 1\,133 QTasks & 0.55 & 214 & 234.8 & 538.1 & 0.58 & 203 & 231.0 & 547.6 \\
Set 3, 5\,818 QTasks & 4.05 & 604 & 17\,613 & 17\,613 & 3.77 & 588 & 17\,613 & 17\,613 \\
Set 4, 7\,315 QTasks & 4.24 & 581 & 17\,613 & 18\,530 & 3.86 & 586 & 17\,613 & 18\,537 \\
\bottomrule
\end{tabular}
\end{table}

The comparison also exposed an effect of the shipped scenario. On Sets~3 and~4, completion time equals the cumulative QPU time in both toolkits, because the shipped scenario passes one scheduler instance to all six cloud QNodes, which then share one queue and run one QTask at a time. With one scheduler per QNode and the corrected lottery, \iq{} completes the four sets in 18.6, 181.8, 4\,164.0 and 4\,068.2 simulated hours, which is 4.2 times sooner for Set~3 and 4.3 times sooner for Set~4. The reports of \iq{} make such effects visible at once, because they draw the timeline of every QNode.

\subsection{Comparison with existing tools}\label{sec:sota}

We compared each component of \iq{} with the tool or theory that is the reference in its field. The tools were selected for the following reasons.
\begin{itemize}
\item iQuantum is the predecessor of \iq{} and the only other simulator of quantum clouds on CloudSim, so it is the baseline for scalability.
\item NetSquid, SeQUeNCe and QuNetSim are the most widely used simulators of quantum networks. SeQUeNCe and QuNetSim are open source and could be run side by side on the same machine.
\item Stim and PyMatching~2 are the standard tools for sampling and decoding stabiliser codes, and Qiskit Aer is the most widely used noisy circuit simulator.
\item Analytic decoy-state theory gives exact values for the gain and QBER of BB84, so it tests the emulator where no tool is needed.
\end{itemize}

\begin{figure}[t]
\centering
\includegraphics[width=\textwidth]{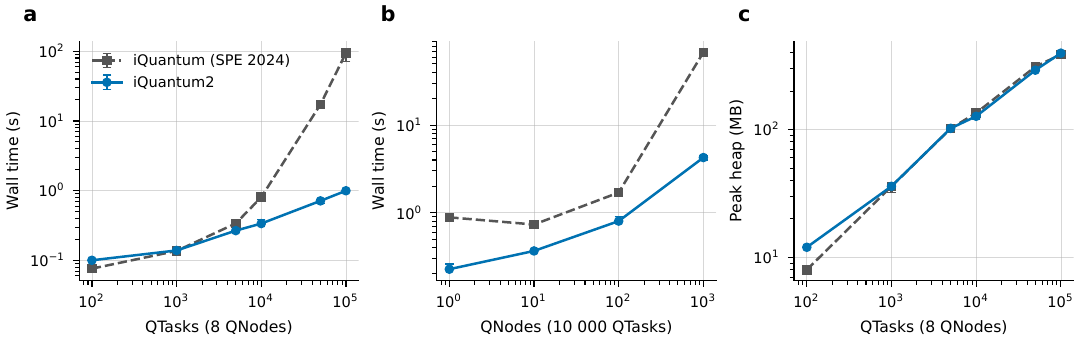}
\caption{Scalability of \iq{} against iQuantum~\cite{nguyen2024iquantum}. Wall time against (a) QTasks with 8 QNodes and (b) QNodes with 10\,000 QTasks, and (c) peak heap. Medians of five runs; bars show the minimum and maximum.}
\label{fig:scalability}
\end{figure}

\textbf{Scalability against iQuantum (E2).} We compiled one workload generator against both toolkits and ran each configuration five times (Figure~\ref{fig:scalability}). With eight QNodes, \iq{} is as fast as iQuantum or slower up to 1\,000 QTasks, where the start-up of the JVM and the larger engine dominates (0.76 times iQuantum's speed at 100 QTasks and 0.99 times at 1\,000). Above that it is 1.27 to 94.6 times faster than iQuantum~\cite{nguyen2024iquantum} and finishes 100\,000 QTasks in 1.0\,s against 94.3\,s. Two list operations that \iq{} inherited from iQuantum cause most of the difference: the broker removed the QTasks it had submitted by searching a list for each of them, and the space-shared scheduler searched its whole waiting queue each time a QTask started. Both were quadratic in the number of QTasks, and the heavy workloads of E9 exposed them; both are now linear and give the same results, as E1 confirms. The linear-time lottery brings the gain in QNodes: with 10\,000 QTasks, \iq{} is 2.0 to 3.9 times faster up to 100 QNodes and 15.9 times faster at 1\,000 QNodes (4.3 against 67.9\,s), as the analysis of Section~\ref{sec:multiarch} predicts. Peak heap grows alike in both toolkits, and every configuration completed all QTasks.

\begin{figure}[t]
\centering
\includegraphics[width=\textwidth]{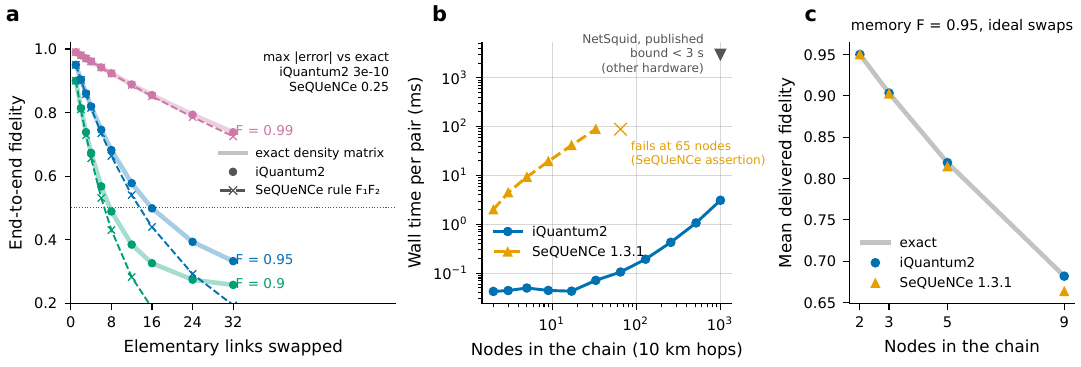}
\caption{The network model of \iq{} against SeQUeNCe~\cite{wu2021sequence} and NetSquid~\cite{coopmans2021netsquid}. (a) End-to-end fidelity after swapping against an exact density matrix; (b) wall time per delivered pair; (c) mean delivered fidelity with memory fidelity 0.95 and ideal swaps.}
\label{fig:network}
\end{figure}

\textbf{Networks against SeQUeNCe and NetSquid (E3).} We checked the fidelity of swapped pairs against an exact density-matrix calculation on chains of 1 to 32 elementary links (Figure~\ref{fig:network}a). The closed form of Equation~\eqref{eq:swap} agrees to $1.1\times10^{-14}$, and the pairs that the simulator delivers agree to $3.3\times10^{-10}$. SeQUeNCe~1.3.1~\cite{wu2021sequence} multiplies fidelities, $F = F_1F_2$, and errs by up to 0.245, because the product rule ignores that two depolarised pairs can still swap into the correct Bell state. On chains of 10\,km hops with ideal swaps (Figure~\ref{fig:network}b), \iq{} needs 0.042 to 0.072\,ms per delivered pair up to 33 nodes and 3.1\,ms at 1\,001 nodes. SeQUeNCe needs 2.0 to 88.8\,ms per pair up to 33 nodes, 48 to 1\,233 times longer, and stopped with an assertion error at 65 nodes. NetSquid~\cite{coopmans2021netsquid} reports a 1\,000-node chain in under 3\,s on other hardware. SeQUeNCe models photon generation and reservation messages, while \iq{} uses heralded links with sampled attempts, so part of this speed comes from modelled detail. The delivered fidelities agree with the exact values on chains of 2 to 9 nodes (Figure~\ref{fig:network}c), while SeQUeNCe falls to 0.663 against 0.682 at nine nodes.

\begin{figure}[t]
\centering
\includegraphics[width=\textwidth]{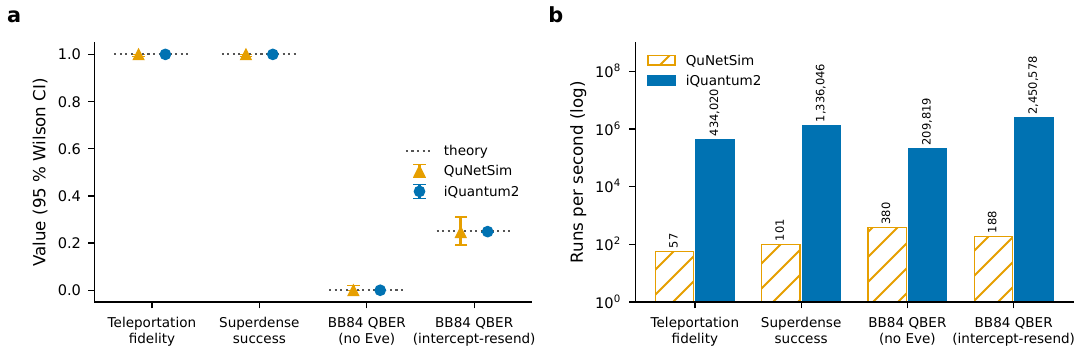}
\caption{The communication engine of \iq{} against QuNetSim~\cite{diadamo2021qunetsim}. (a) Protocol results against theory, with 95\,\% Wilson intervals; (b) completed runs per second.}
\label{fig:protocols}
\end{figure}

\textbf{Protocols against QuNetSim (E4).} We ran teleportation, superdense coding and BB84 in \iq{} and in QuNetSim~\cite{diadamo2021qunetsim}, each with its own built-in operations on ideal channels (Figure~\ref{fig:protocols}). Both tools agreed with theory. Under full intercept-resend, the QBER was 0.2485 in \iq{} ($[0.2448, 0.2524]$) and 0.2462 in QuNetSim ($[0.1916, 0.3105]$), against 0.25 in theory. \iq{} completed 552 to 13\,273 times more runs per second, because QuNetSim runs each host as a thread in real time while \iq{} runs protocols as events. For the same wall time, its confidence intervals are therefore up to 15 times narrower.

\begin{figure}[t]
\centering
\includegraphics[width=\textwidth]{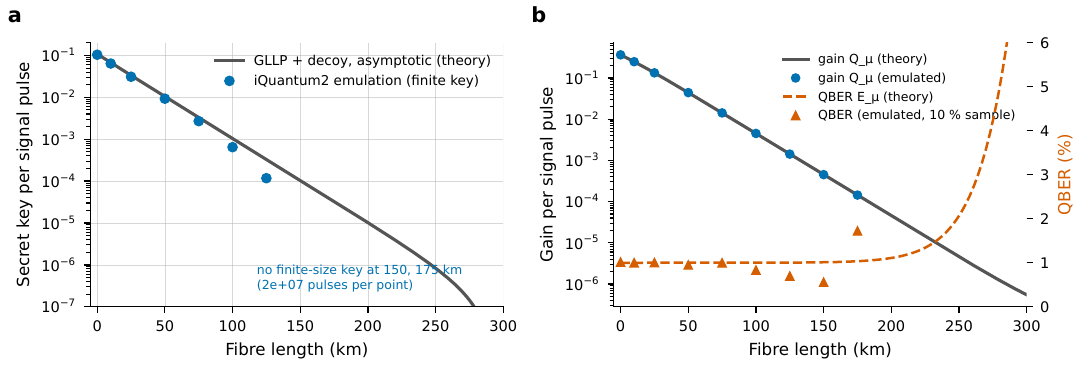}
\caption{Decoy-state BB84 in \iq{} against theory~\cite{cao2022evolution,wiesemann2026decoy}. (a) Finite-size secret key per signal pulse against the asymptotic rate; (b) gain and QBER against theory.}
\label{fig:qkd}
\end{figure}

\textbf{QKD against decoy-state theory (E7).} We emulated BB84 with $2\times10^7$ pulses per distance and compared it with the analytic decoy-state model~\cite{cao2022evolution,wiesemann2026decoy} (signal 0.5, decoy 0.1, vacuum decoys, 0.2\,dB/km, 1\,\% misalignment, detector efficiency 0.9, dark counts $10^{-7}$). The emulated gain matches the theory within 1.2\,\% up to 175\,km (Figure~\ref{fig:qkd}). The QBER stays near the expected 1\,\% up to 100\,km and scatters beyond, where few counts remain. The finite key stays below the asymptotic rate at every distance, and no finite key is produced at 150 and 175\,km. At every distance that produced a key, the estimated single-photon fraction stayed below the true value, which only the emulator knows, so the estimates were conservative.

\begin{figure}[t]
\centering
\includegraphics[width=0.5\textwidth]{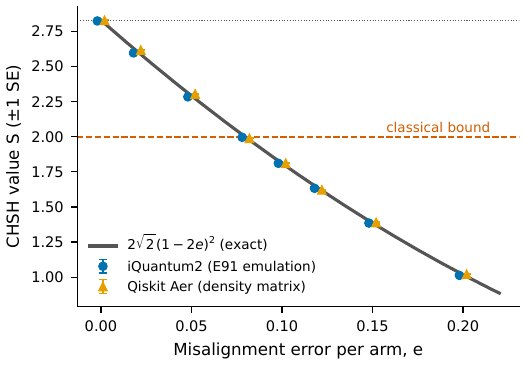}
\caption{CHSH value of \iq{} and Qiskit Aer~\cite{javadiabhari2024qiskit} against the misalignment error per arm, with the exact value.}
\label{fig:chsh}
\end{figure}

\textbf{Bell tests against Qiskit Aer (E8).} We measured the CHSH value $S$ on Bell pairs with a misalignment error $e$ per arm from 0 to 0.2, where $S = 2\sqrt{2}\,(1-2e)^2$. The density-matrix engine of \iq{} and Qiskit Aer~\cite{javadiabhari2024qiskit} agree with each other and with the exact value at all eight points within four standard errors (Figure~\ref{fig:chsh}); at $e = 0.1$ the exact value is 1.8102, \iq{} gives $1.8106 \pm 0.0084$ and Aer $1.8106 \pm 0.0040$. The security primitives agree with their exact values as well (Table~\ref{tab:primitives}). The false-reject and false-accept rates of entity authentication match the binomial tails at every threshold. A counterfeiter of Wiesner money who measures each qubit succeeds with probability $(5/8)^n$, and the emulation gives 0.02345 against 0.02328 for eight qubits. For the PUF, 40 rounds reject the measure-and-resend attack in 98.4\,\% of the trials and optimal cloning in 82.0\,\%, while 99.92\,\% of the genuine devices pass~\cite{arapinis2021qpuf}.

\begin{table}[t]
\caption{Security primitives against their exact values (emulated, exact value in parentheses).}
\label{tab:primitives}
\centering
\footnotesize
\rowcolors{2}{QPUTwinStripe}{white}
\begin{tabular}{@{}l l r r@{}}
\toprule
\rowcolor{QPUTwinHeader}
\textbf{Primitive} & \textbf{Setting} & \textbf{Honest party} & \textbf{Attacker} \\
\midrule
Entity authentication & threshold 0.05 & FRR 0.1719 (0.1741) & FAR, half secret 0.0211 (0.0203) \\
Entity authentication & threshold 0.10 & FRR 0.0150 (0.0143) & FAR, half secret 0.1430 (0.1450) \\
Wiesner money & 2 qubits & accepted 1.0000 & counterfeit 0.38700 (0.39063) \\
Wiesner money & 8 qubits & accepted 1.0000 & counterfeit 0.02345 (0.02328) \\
Quantum-readout PUF & 40 rounds & accepted 0.9992 & measure-resend 0.0158; cloning 0.1800 \\
\bottomrule
\end{tabular}
\end{table}

\begin{figure}[t]
\centering
\includegraphics[width=\textwidth]{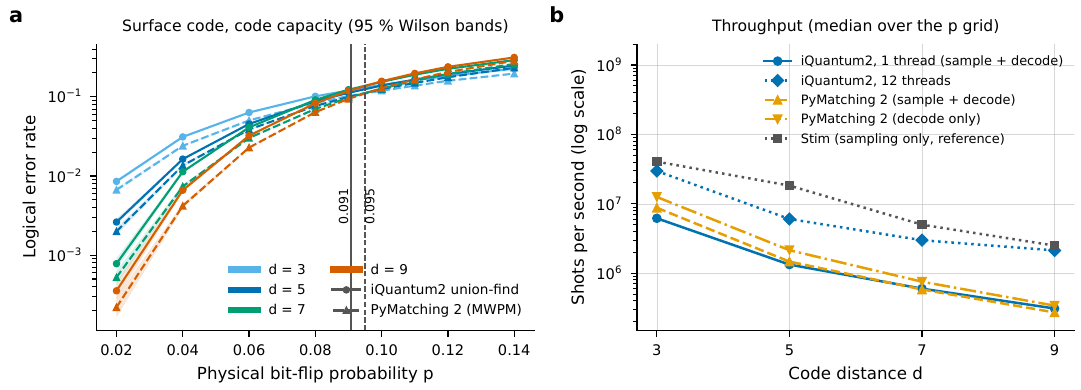}
\caption{The error-correction engine of \iq{} against PyMatching~2~\cite{higgott2025sparse} and Stim~\cite{gidney2021stim}. (a) Logical error rate of the rotated surface code under code-capacity noise, with 95\,\% Wilson bands; (b) throughput of sampling and decoding.}
\label{fig:qec}
\end{figure}

\textbf{Error correction against Stim and PyMatching~2 (E5, E6).} We sampled the rotated surface code under code-capacity bit-flip noise with $2\times10^5$ shots per point and decoded the same check matrices with the union-find decoder of \iq{} and with PyMatching~2~\cite{higgott2025sparse}; Stim~\cite{gidney2021stim} gave the reference for sampling speed (Figure~\ref{fig:qec}). MWPM is more accurate, as expected: union-find has 1.20 times as many logical failures. The crossings for $d = 3$ to 9 give thresholds of 0.0908 for weighted union-find, close to the 9.9\,\% reported for this decoder at large size~\cite{delfosse2021almost}, and 0.0949 for PyMatching~2. On one thread, \iq{} samples and decodes 6.19 to 0.31 million shots per second, 0.70 to 1.15 times the rate of PyMatching~2 with Stim sampling (0.56 to 1.05 times in the repeat run reported under E9), and it is faster from $d = 7$ in this run. On 12 threads it reaches 29.7 to 2.1 million shots per second with failure counts identical to the single-threaded run.

\begin{figure}[t]
\centering
\includegraphics[width=\textwidth]{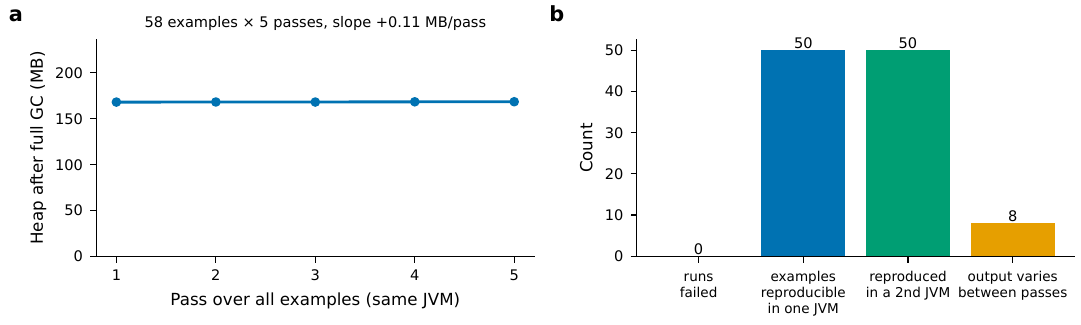}
\caption{Stability of \iq{}: (a) heap after a full garbage collection over five passes of 58 examples in one JVM; (b) failed runs, reproducible examples and examples whose output varies between passes.}
\label{fig:stress}
\end{figure}

\textbf{Stability over long runs (E9).} We ran every example that can share a JVM five times in one JVM, 290 runs in all, and the other 50 examples in separate JVMs (Figure~\ref{fig:stress}). No run failed, and the heap after a full garbage collection stayed at 168\,MB in every pass (slope 0.11\,MB per pass), so repeated simulations in one JVM do not leak memory. Fifty examples printed byte-identical output in every pass and in a second JVM; the eight that varied use the unseeded lottery of iQuantum, print their own wall time or depend on global logging handlers. QKD with $10^8$ pulses at 50\,km, a repeater chain of 2\,001 nodes and a distance-25 surface code with $10^6$ shots completed in 33.0, 0.2 and 3.0\,s. Heavier single runs completed as well: QKD with $10^9$ pulses in 208\,s, a repeater chain of 10\,001 nodes in 1.5\,s, a distance-31 surface code with $10^7$ shots in 38\,s on 12 threads, and $10^6$ QTasks on 8 and on 1\,000 QNodes in 6.4 and 532\,s. The $10^9$-pulse run first took 44 minutes, because privacy amplification multiplied the key by its Toeplitz matrix column by column; \iq{} now computes the same hash as a Karatsuba product over GF(2) for long keys, which gives identical keys. To check that the measured numbers repeat, we reran the complete suite, E1 to E10, on the same machine 17 days later. Every deterministic output was identical, among them the 1\,152 rows of E1, the swap errors of E3, the extreme runs of E9 and the 63 twin results of E10, and every statistical test passed again. Ratios of wall times changed by at most 8\,\%: the speed-up over iQuantum at 1\,000 QNodes was 16.3 instead of 16.1, and the ratio of runs per second over QuNetSim 533 to 13\,341 instead of 552 to 13\,273. (E2 as reported above was measured once more after the two list operations were made linear; E1 then still gave identical deterministic rows, with $p$-values between 0.012 and 1.000 for the stochastic examples, as expected by chance across ten tests.) The exception was PyMatching~2, whose own throughput rose by 8 to 35\,\% in the repeat, so that the single-threaded rate of \iq{} fell to 0.56 to 1.05 times its rate. We therefore read the two single-threaded decoders as being on par, without ranking them.

\begin{table}[t]
\caption{Summary of the comparison with existing tools.}
\label{tab:sota}
\centering
\footnotesize
\rowcolors{2}{QPUTwinStripe}{white}
\begin{tabular}{@{}p{2.4cm} p{4.3cm} p{4.6cm} p{3.9cm}@{}}
\toprule
\rowcolor{QPUTwinHeader}
\textbf{Reference} & \textbf{Agreement} & \textbf{Where \iq{} improves} & \textbf{Where the reference is stronger} \\
\midrule
iQuantum~\cite{nguyen2024iquantum} & Identical rows; lottery runs agree & 1.3-94.6$\times$ faster above 1\,000 QTasks; corrected lottery; twin estimates instead of attributes (up to 6.7$\times$ apart) & 0.76$\times$ at 100 QTasks (start-up) \\
NetSquid~\cite{coopmans2021netsquid} & Chains of 1\,000 nodes in both & Cloud, QPUs and QKD on the same clock; open licence & More physical detail \\
SeQUeNCe~\cite{wu2021sequence} & Delivered fidelity on short chains & Exact swaps ($3.3\times10^{-10}$ against 0.245); 48-1\,233$\times$ faster; beyond 33 nodes & Photon-level generation and reservation \\
QuNetSim~\cite{diadamo2021qunetsim} & All protocols agree with theory & 552-13\,273$\times$ more runs per second; decoys, post-processing, audit & Real-time host threads \\
Stim, PyMatching~2~\cite{gidney2021stim,higgott2025sparse} & Thresholds 0.091 and 0.095 & Sampling and decoding on the clock with deterministic threads; 2.1-29.7\,M shots/s & MWPM 1.20$\times$ fewer failures; circuit-level noise \\
Qiskit Aer~\cite{javadiabhari2024qiskit} & CHSH within four standard errors & Bell tests on calibrated twins in the same run & General circuit simulation \\
Decoy-state theory~\cite{cao2022evolution,wiesemann2026decoy} & Gain within 1.2\,\%; conservative estimates & Ground-truth audit of every key & Composable finite-key proofs \\
\bottomrule
\end{tabular}
\end{table}

\textbf{Discussion.} Table~\ref{tab:sota} brings the comparisons together, and three observations follow from it. First, the wider scope of \iq{} costs no accuracy. Where an exact reference exists, \iq{} agrees with it, and in the bookkeeping of swaps it is more accurate than SeQUeNCe. Second, most speed-ups come from better algorithms. The lottery and the handling of QTask lists became linear, the swap rule became a closed form, the link attempts and the error samples are drawn geometrically instead of one by one, and protocols run as events instead of threads. Third, \iq{} answers questions that no single reference can. The attribute model of iQuantum cannot show that the calibrated model of IonQ Forte gives a 10-qubit QTask five times the time of a 2-qubit one, and no physical QKD experiment can tell that a key is LEAKED. Each reference remains stronger inside its own layer: NetSquid and SeQUeNCe model more physical detail of a network, PyMatching~2 decodes more accurately, and composable proofs give stronger guarantees than an emulator. Where a study needs that detail, \iq{} can hand the layer to the specialised tool, and it remains the only tool that connects all layers on one clock.

\section{Conclusions and Future Work}\label{sec:conclusion}

Managing quantum computing systems is hard because the resources that matter, QPUs of different architectures, quantum networks, QKD links and error-corrected workloads, interact on one time line, while existing simulators model each of them on a clock of its own. In this paper, we put forward \iq{}, an extension of iQuantum that now supports the full CloudSim~7 and its examples and adds three new components. The Multi-Architecture component executes QTasks on digital twins of trapped-ion and superconducting QPUs and places them with a corrected lottery in linear time. The Networking component distributes entanglement over repeater networks, emulates quantum communication qubit by qubit, and audits and supplies QKD keys on the clock. The Fault-Tolerance component injects QPU failures, recovers QTasks by retries and checkpoints, and plans logical workloads for the surface code. The components are loosely coupled: each one can be used alone, and the shared clock and callbacks combine them in one environment, from the Java API, from a validated scenario file or from the Studio application. The three case studies show what this combination reveals. In the multi-architecture cloud, the attribute model of iQuantum departed from the twins' hardware-time estimates by up to 6.7 times and had no fidelity, while the twins reported fidelities down to 0.26 and hardware times that span more than three orders of magnitude for the same circuit. In the networked environment, repeaters raised the entanglement rate over 400\,km from $3.8\times10^{-6}$ to 98.9 pairs per second, jobs of a QKD-secured workflow waited up to about 20\,s for key behind a 1\,s QPU step, and the ground-truth audit exposed, in all 30 seeds, a photon-number-splitting attack that left the QBER at 1.02\,\% while Eve knew 62\,\% of the raw key. In the fault-tolerant environment, checkpoints cut the QPU time wasted by failures from 2\,604 to 0.72\,s on average over 50 seeds and kept every QTask alive. These case-study results are means over independent seeds, with 95\,\% confidence intervals. \iq{} reproduces the results of iQuantum and runs all 83 examples of CloudSim~7, and its reports revealed two defects of the iQuantum lottery and a shared scheduler that serialised six cloud QNodes in the shipped cloud-edge scenario. Against the reference tools, it agrees wherever an exact value exists, and it runs 95 times faster than iQuantum with 100\,000 QTasks and 16 times faster with 1\,000 QNodes, 48 to 1\,233 times faster than SeQUeNCe per delivered pair and 552 to 13\,273 times faster than QuNetSim per protocol run.

In future work, we plan to drive the twins with calibrations captured at the time of each run, to add circuit-level noise to the error-correction engine and to add a composable finite-key analysis to the QKD model. We also plan to distribute simulations across machines for very large networks, to model the queues of the twin service inside the simulation, and to use \iq{} as a training environment for learning-based schedulers of quantum clouds. The built-in policies of \iq{} for placement, routing and recovery are meant as baselines for such work.

\section*{AUTHOR CONTRIBUTIONS}
\textbf{Koustav Kumar Mondal: }Conceptualization, Methodology, Software, Validation, Investigation, Data Curation, Writing Original Draft, Review \& Editing, Visualization; \textbf{Rajkumar Buyya:} Conceptualization, Methodology, Supervision, Validation, Writing, Review \& Editing.
\section*{Acknowledgments}
The authors thank Nilotpal Kapri Joint Ph.D. Student of the Academy of Scientific and Innovative Research (AcSIR) and the University of Melbourne for fully testing iQuantum2 in every aspect. Open access publishing facilitated by The University of Melbourne, as part of the Wiley - The University of Melbourne agreement via the Council of Australian University Librarians.
\section*{FUNDING INFORMATION}
No funding was received for this manuscript
\section*{Conflict of Interest}
The authors declare that they have no known competing financial interests or personal relationships that could have appeared to influence the work reported in this paper.
\section*{Data Availability Statement}
The source code of \iq{} and its scenarios are openly available at \url{https://github.com/Cloudslab/iQuantum} under the Apache-2.0 licence, and its documentation at \url{https://koustavmondal.com/iquantum2-docs/}.

\bibliography{references}

\end{document}